%% file: main.tex
\documentclass{article}

\newif\ifmarkchanges \markchangesfalse
\newif\ifauthornotes \authornotestrue
\ifdefined\cleancopy \markchangesfalse \authornotesfalse \fi
\ifdefined\inlinerevonly \markchangestrue \fi

\usepackage{arxiv}
\usepackage[T1]{fontenc}
\usepackage[utf8]{inputenc}
\usepackage{amsmath,amssymb,amsthm,mathtools}
\usepackage{graphicx}
\usepackage[table]{xcolor}
\usepackage[square,authoryear]{natbib}
\usepackage{booktabs}
\usepackage{multirow}
\usepackage{array}
\usepackage{caption}
\usepackage{subcaption}
\usepackage{algorithm}
\usepackage{algpseudocode}
\usepackage{enumitem}
\usepackage{microtype}
\usepackage{placeins}
\usepackage{tikz}
\usetikzlibrary{arrows.meta}
\usepackage{hyperref}

\renewcommand{\undertitle}{A Preprint}
\renewcommand{\headeright}{A Preprint}
\renewcommand{\shorttitle}{Physics-Informed Neural Networks for Hybrid Dynamical Systems}

\definecolor{linkblue}{rgb}{0.0,0.2,0.6}
\ifmarkchanges
  
  \ifdefined\inlinerevonly
    \newenvironment{revblock}{}{}
  \else
    \newenvironment{revblock}{\color{blue}\nobreak}{}
  \fi
  \DeclareCaptionFont{rev}{\color{blue}}
  \hypersetup{hidelinks}
\else

  \DeclareCaptionFont{rev}{}
  \hypersetup{colorlinks=true,linkcolor=linkblue,citecolor=linkblue,urlcolor=linkblue}
\fi
\ifauthornotes
  \newcommand{\authornote}[1]{{\color{red}\small\sffamily[#1]}}
  \newcommand{\placeholder}[1]{{\color{black}#1}}
\else
  \newcommand{\authornote}[1]{}
  \newcommand{\placeholder}[1]{#1}
\fi

\newtheoremstyle{plain}{5pt plus 2pt minus 1pt}{5pt plus 2pt minus 1pt}{\itshape}{}{\bfseries}{.}{.5em}{}
\newtheoremstyle{definition}{5pt plus 2pt minus 1pt}{5pt plus 2pt minus 1pt}{\normalfont}{}{\bfseries}{.}{.5em}{}
\theoremstyle{plain}
\newtheorem{theorem}{Theorem}
\newtheorem{proposition}{Proposition}

\newtheorem{corollary}{Corollary}
\theoremstyle{definition}
\newtheorem{definition}{Definition}
\newtheorem{assumption}{Assumption}
\newtheorem{example}{Example}
\newtheorem{problem}{Problem}
\newtheoremstyle{factstyle}{5pt plus 2pt minus 1pt}{5pt plus 2pt minus 1pt}{\normalfont}{}{\itshape}{.}{.5em}%
  {\thmname{#1}\thmnumber{ #2}\thmnote{ (#3)}}
\theoremstyle{factstyle}
\newtheorem{fact}{Fact}
\theoremstyle{remark}

\renewcommand{\paragraph}[1]{\par\smallskip\noindent\textbf{#1}\ \ignorespaces}

\newcommand{\R}{\mathbb{R}}

\DeclareMathOperator{\dom}{dom}

\title{Physics-Informed Neural Networks for Hybrid Dynamical Systems: Inversion, Surrogate Modeling, and Error Bounds}

\author{%
  \placeholder{Shivanshu Tripathi}\\
  \placeholder{Department of Electrical and Computer Engineering}\\
  \placeholder{University of California, Riverside}\\
  \placeholder{\texttt{strip008@ucr.edu}}
  \And
  \placeholder{Maziar Raissi}\\
  \placeholder{Department of Mathematics}\\
  \placeholder{University of California, Riverside}\\
  \placeholder{\texttt{maziarr@ucr.edu}}
}
\date{December 7, 2026}

\hypersetup{
  pdftitle={Physics-Informed Neural Networks for Hybrid Dynamical Systems: Inversion, Surrogate Modeling, and Error Bounds},
  pdfkeywords={physics-informed neural networks, hybrid dynamical systems, inverse problems, surrogate modeling}
}

\begin{document}
\maketitle

\input{sections/00_abstract}
\input{sections/01_intro}
\input{sections/02_problem}
\input{sections/03_method}
\input{sections/04_theory}
\input{sections/05_experiments}
\input{sections/06_conclusion}
\input{sections/07_statements}

\bibliographystyle{plainnat}
\bibliography{refs}

\clearpage
\appendix
\input{sections/appendix}
\end{document}

%% file: sections/00_abstract.tex
\begin{abstract}
Hybrid dynamical systems flow continuously and jump at state-dependent
events, and a single smooth physics-informed neural network (PINN)
cannot capture these jumps. Hybrid-time PINNs (HT-PINNs) use one network
per flow interval and trainable jump times. For the inverse problem of
identifying parameters and jumps from noisy output measurements, we also
train the parameters and find the number of jumps and their triggering
guards by accepting a candidate that fits the data and has a small
{defect}, a measure of how far it is from being a solution. For a
surrogate model over a parameter range, the networks take the parameters
as inputs. We prove that zero defect characterizes solutions, that a
sufficiently small defect at the true parameter implies the correct
number of jumps and triggering guards and bounds the jump-time and
trajectory errors, and that, for identifiable parameters and noise-free
data, the estimated parameters converge to the true ones as the defect
and the misfit vanish. We apply HT-PINNs to two hybrid systems: a bouncing
ball, and the extraction of a press-fitted pin that sticks and slips, a
robotic disassembly task simulated in MuJoCo. For each, they compute the
solution for known parameters, identify the restitution or friction
coefficients and the jumps from noisy measurements, and give a surrogate
over a range of parameters.
\end{abstract}

%% file: sections/01_intro.tex
\section{Introduction}
\label{sec:intro}

Many physical systems evolve smoothly most of the time but change abruptly at discrete events, for example a ball bouncing on the ground, a robotic arm making and breaking contact with an object, the opening and closing of a power switch, or a thermostat turning a heater on. Such systems are modeled as \emph{hybrid dynamical systems}~\citep{vanderschaft2000introduction,lygeros2003dynamical,goebel2009hybrid,goebel2012hybrid}. Impacts, dry friction and unilateral contacts are classical sources of such behavior in mechanics~\citep{stewart2000rigid,leine2004dynamics,brogliato2016nonsmooth}. This work is motivated by real-time decision making, which needs fast models of such systems. A decision, for example how a robot should pull a part out of an assembly, is checked by predicting its outcome. A physics simulator such as MuJoCo~\citep{todorov2012mujoco} computes this prediction by integrating the dynamics in small time steps. It has to be run again for every decision and every value of the physical parameters, which takes too long when many cases have to be checked. A trained neural network gives the jump times and the state at any time directly, without time stepping, and for many parameter values at once, which is much faster.

In these applications, two problems appear. In the \emph{inverse problem}, physical parameters, such as restitution or friction coefficients, need to be identified from measurements of a few outputs. In \emph{surrogate modeling}, solutions need to be computed quickly for different values of the parameters without re-training. Both problems are harder for hybrid dynamical systems due to the jumps of their solutions. The solution of a hybrid system depends on discrete quantities, the number of jumps and the sequence of modes, which change with the parameters and are usually not measured; and it is discontinuous in time at jump times that also depend on the parameters, and are therefore unknown as well.

Physics-informed neural networks (PINNs)~\citep{lagaris1998artificial,raissi2019physics,karniadakis2021physics} have become a widely used tool to incorporate the physics of the system in neural networks to model smooth functions. A PINN represents the solution of a differential equation by a neural network and trains it to fit the data and to satisfy the equation at collocation points, with derivatives computed exactly by automatic differentiation~\citep{baydin2018automatic}. Unknown parameters are identified by training them together with the network, and a surrogate over a range of parameters is obtained by making the parameters inputs of the network. In solid mechanics, for instance, \citet{haghighat2021physics} identified elastic and elastoplastic parameters with PINNs, accelerated repeated identifications by transfer learning, and built surrogate models for sensitivity analysis.

Hybrid systems add a difficulty due to jumps which a single neural network cannot capture. A single neural network captures a smooth function of time, whereas a solution of a hybrid system jumps. Regularizing the jumps, for instance by replacing a rigid impact by a stiff spring--damper contact, trades this difficulty for stiffness, and stiff, nearly discontinuous dynamics are themselves hard to learn~\citep{pfrommer2020contactnets,parmar2021fundamental,bianchini2022generalization}.
PINNs have been applied to nonsmooth frictional dynamics by building complementarity formulations into the training of the network~\citep{li2024physics}. Domain-decomposition PINNs~\citep{jagtap2020conservative,jagtap2020extended,penwarden2023unified} assign separate networks to subdomains and couple them through interface conditions, but their interfaces are fixed in advance and the solution is continuous across them; other PINNs learn free boundaries~\citep{wang2021deep} or move interfaces to locate discontinuities~\citep{peng2025adversarial}. Closest to the present work, piecewise networks have been used for impulsive equations with jumps at prescribed times~\citep{chen2025piecewise}, for power-system transients with known event times~\citep{hao2026event}, for the identification of switched power converters whose topology durations are trained~\citep{xiang2025extended}, and for the detection of a change point in the parameters of an ordinary differential equation~\citep{bai2026residual}. In a hybrid system, however, the jumps occur at times determined by state-dependent guards, the states before and after a jump are related by a reset map, and the number of jumps, hence of subdomains, and the sequence of modes are unknown.

Switched and piecewise affine models are classically identified by clustering, algebraic, mixed-integer, or bounded-error methods~\citep{ferraritrecate2003clustering,vidal2003algebraic,roll2004identification,bemporad2005bounded,paoletti2007identification,garulli2012survey,lauer2019hybrid}; sparse regression has been extended to nonlinear hybrid models~\citep{mangan2019model}, and online hybrid algorithms~\citep{johnson2024robust} estimate parameters of hybrid systems in the framework of \citet{goebel2012hybrid}. Neural ordinary differential equations~\citep{chen2018neural} have been equipped with learned event functions~\citep{chen2021learning}, stochastic mode transitions~\citep{poli2021neural}, and change-point detection~\citep{shi2021segmenting}. Differentiable simulators and contact models backpropagate through impacts to identify masses~\citep{belbuteperes2018end} and restitution and friction coefficients~\citep{zhong2021extending}, while implicit or physically structured networks model contact dynamics~\citep{pfrommer2020contactnets,hochlehnert2021learning,djeumou2022neural}. These approaches learn the hybrid model itself or differentiate through a simulator and its event detection.
A preliminary version of the hybrid-time PINN (HT-PINN), with one network per flow interval and trainable jump times, appeared in~\citet{tripathi2026hybrid}, which also introduced the disassembly task of Section~\ref{sec:exp-pin} and solved inverse problems, choosing the number of jumps by the loss. This work adds a new acceptance test, theoretical guarantees, transfer learning and surrogate modeling.

We make four contributions. First,
we propose HT-PINNs, which use one network per flow interval and trainable jump times to capture the jumps of hybrid dynamical systems. We infer the jump structure (the number of jumps and their triggering guards) from noisy gradient measurements alone.
Second, in the inverse problem, an HT-PINN identifies the physical parameters, the jumps, and the unmeasured states from noisy measurements.
In the surrogate problem, with the parameters as additional network inputs and parameter-dependent jump times, a single HT-PINN trained without data is a surrogate over a range on which the jump structure is fixed.
Third, we prove that every zero-defect candidate is a solution and every solution with distinct interior jump times has zero defect; that a candidate whose defect at the true parameter is small enough has the correct jump structure, with jump-time and trajectory errors at most a constant times the defect (Theorem~\ref{thm:main}). We also show that for an identifiable parameter and noise-free data, the estimate converges to the true parameter as the defect and data misfit vanish (Corollary~\ref{cor:inverse}).
Fourth and finally, we illustrate the
effectiveness of our algorithm on the examples of a bouncing ball and on the extraction of a press-fitted pin in robotic disassembly task simulated in MuJoCo~\citep{todorov2012mujoco}.

%% file: sections/02_problem.tex
\paragraph{Notation.} We write $\mathbb{R}_{\ge 0}$ for the nonnegative real numbers and
$\mathbb{N} = \{0,1,2,\dots\}$ for the nonnegative integers, $\lVert\cdot\rVert_2$ for the
Euclidean norm of a vector, $|a|$ for the absolute value of a scalar $a$, and
$[a]_+ = \max\{a,0\}$ for its positive part.

\section{Problem Formulation}
\label{sec:formulation}

\subsection{Hybrid Dynamical Systems}
\label{sec:hs}

A hybrid dynamical system combines continuous flows with
instantaneous jumps \citep{goebel2012hybrid}. We consider
families of hybrid systems of the form
\begin{equation}\label{eq:hs}
\mathcal{H}_\mu :\
\begin{cases}
\dot x \in F(x,\mu), & x \in C_\mu,\\
x^+ \in G(x,\mu), & x \in D_\mu,
\end{cases}
\qquad y = h(x),
\end{equation}
where $x$ is the state, $y$ is the output, and
$\mu \in \mathcal{M} \subset \mathbb{R}^{n_\mu}$ is a
vector of constant parameters. While $x$ is in the  {flow set} $C_\mu$,
it changes continuously according to the  {flow map} $F$. When
$x$ is in the  {jump set} $D_\mu$, it can jump instantly to a new value
$x^+$ given by the  {jump map} $G$. The  {output map} $h$ gives the
measured output.

The state is $x = (\xi,\sigma)$, where $\xi \in \mathbb{R}^{n_\xi}$ contains the physical
variables and the {mode} $\sigma$ takes values in a finite set $\Sigma \subset \mathbb{N}$.
The mode changes only at jumps: in mode $\sigma$ the physical
variables follow a vector field $f_\sigma(\cdot,\mu)$, that is, $\dot\xi = f_\sigma(\xi,\mu)$
and $\dot\sigma = 0$.

\paragraph{Physics of guards, flows and jumps.} {As in hybrid automata
\citep{lygeros2003dynamical}, we describe the flow and jump sets through
guards and the jump map through resets.} Each mode $\sigma$ has finitely many known
{guard functions} $\gamma_{\sigma,i}(\xi,\mu):\R^{n_\xi}\to\R$, $i \in I(\sigma)$, which
decide when the state flows and when it jumps. Along the
flow of mode $\sigma$, guard $i$ changes at the rate
$\dot\gamma_{\sigma,i}(\xi,\mu) := \nabla_\xi \gamma_{\sigma,i}(\xi,\mu)^\top f_\sigma(\xi,\mu)${,
the Lie derivative of $\gamma_{\sigma,i}$ along $f_\sigma$}.
A guard is  {active} if it has been
reached and the state is not moving away from it:
\begin{equation}\label{eq:active}
A_\sigma(\xi,\mu) = \{\, i \in I(\sigma) :\ \gamma_{\sigma,i}(\xi,\mu) \le 0,\
\dot\gamma_{\sigma,i}(\xi,\mu) \le 0 \,\}.
\end{equation}
The flow and jump sets are
\begin{equation}\label{eq:CD}
\begin{aligned}
C_\mu &= \{(\xi,\sigma) : \gamma_{\sigma,i}(\xi,\mu) \ge 0 \text{ for all } i \in I(\sigma)\},\\
D_\mu &= \{(\xi,\sigma) : A_\sigma(\xi,\mu) \neq \emptyset\}.
\end{aligned}
\end{equation}
A jump triggered by guard $i$ updates the physical variables
with the  {reset map} $R_{\sigma,i}(\cdot,\mu)$ and switches the mode to
$\nu(\sigma,i) \in \Sigma$. The flow and jump maps are thus
\begin{equation}\label{eq:FG}
\begin{aligned}
F(x,\mu) &= \{(f_\sigma(\xi,\mu),\, 0)\},\\
G(x,\mu) &= \{(R_{\sigma,i}(\xi,\mu),\, \nu(\sigma,i)) : i \in A_\sigma(\xi,\mu)\}.
\end{aligned}
\end{equation}

\begin{example}[Bouncing ball]\label{ex:ball}
A ball with height $q$ and velocity $v$ falls under gravity $g$
and bounces on the ground with restitution coefficient $\mu\in(0,1]$.
Here, $\xi=(q,v)$ and there is a single mode with $f(\xi)=(v,-g)$. The
guard is $\gamma(\xi)=q$ with $\dot\gamma(\xi)=v$, and the reset
$R(\xi,\mu)=(q,-\mu v)$. The guard is active when $q\leq0$ and $v\leq 0$,
i.e., the ball jumps when it reaches the ground moving downwards. Right
after an impact the guard is no longer active and the ball flows again with
$q=0$ and $v>0$.
\end{example}

\begin{assumption}[{Lipschitz continuity}]\label{ass:regularity}
For all $\sigma \in \Sigma$ and $i \in I(\sigma)$,
{$\gamma_{\sigma,i}(\cdot,\mu)$ is continuously differentiable for every
$\mu \in \mathcal{M}$, and}
the maps $f_\sigma$, $R_{\sigma,i}$, $\gamma_{\sigma,i}$ and $\nabla_\xi \gamma_{\sigma,i}$ are locally Lipschitz in
$(\xi,\mu)$ on $\mathbb{R}^{n_\xi} \times \mathcal{M}$, and the output map $h$ is continuous.
\end{assumption}

{The rates $\dot\gamma_{\sigma,i} = \nabla_\xi \gamma_{\sigma,i}^\top f_\sigma$
are locally Lipschitz too, as inner products of locally Lipschitz
maps.}
Under Assumption~\ref{ass:regularity}, the sets $C_\mu$ and $D_\mu$ are closed, $F$
is continuous and $G$ is outer semicontinuous {and locally bounded}, so every $\mathcal{H}_\mu$
satisfies the hybrid basic conditions of \citep[Ch.~6]{goebel2012hybrid}
and is well posed.

\subsection{Solution of Hybrid Dynamical Systems}
\label{sec:solutions}

Solutions of $\mathcal{H}_\mu$ are parameterized by the time $t$ and by the
number of jumps $j$ that have occurred. A solution {$\phi$} on $[0,T]$
with $J$ jumps is defined on a {hybrid time domain}
\begin{equation}\label{eq:hdomain}
\dom\phi = \bigcup_{j=0}^{J} \big([\tau_j,\tau_{j+1}] \times \{j\}\big) \subset \mathbb{R}_{\ge 0} \times \mathbb{N},
\end{equation}
where $0 = \tau_0 \le \tau_1 \le \cdots \le \tau_J \le \tau_{J+1} = T$ and
$\tau_1,\dots,\tau_J$ are the  {jump times}.

\begin{definition}[Solution]\label{def:solution}
Let $\mu \in \mathcal{M}$. A function $\phi = (\xi,\sigma)$
on a hybrid time domain~\eqref{eq:hdomain} is a  {solution} of $\mathcal{H}_\mu$ on $[0,T]$ if
the following two conditions hold.
\begin{enumerate}[label=(\roman*), wide=0pt, labelsep=\fontdimen2\font]
\item  {Flow}: For each $j$ with $\tau_j < \tau_{j+1}$, the map $t \mapsto \phi(t,j)$
is continuously differentiable on $[\tau_j,\tau_{j+1}]$ and, for all
$t \in (\tau_j,\tau_{j+1})$,
\begin{equation}\label{eq:flow}
\phi(t,j) \in C_\mu, \qquad \dot\phi(t,j) \in F\big(\phi(t,j),\mu\big).
\end{equation}
\item  {Jump}: For each $j = 1,\dots,J$,
\begin{equation}\label{eq:jump}
\phi(\tau_j,j-1) \in D_\mu, \qquad \phi(\tau_j,j) \in G\big(\phi(\tau_j,j-1),\mu\big).
\end{equation}
\end{enumerate}
\end{definition}

\begin{figure}[t]
\centering
\includegraphics{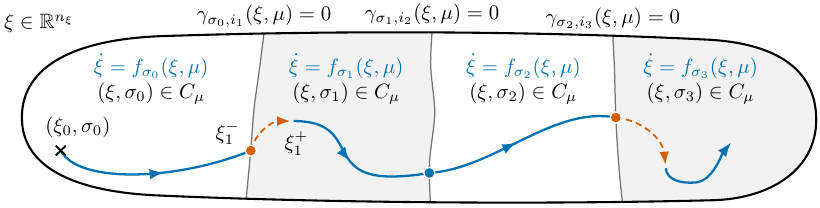}
\caption{A solution of $\mathcal{H}_\mu$ with three jumps. The state flows in the flow set of a mode until the triggering guard vanishes, and then jumps by the reset map. At the second jump (blue dot) the reset is the identity.}
\label{fig:hybrid-solution}
\end{figure}

Figure~\ref{fig:hybrid-solution} shows a solution with three jumps.
The mode of a solution is constant on each flow interval.
We write $\sigma_j$ for the mode on the {interval $[\tau_j,\tau_{j+1}]$}, and
$\xi_j^- = \xi(\tau_j,j-1)$ and $\xi_j^+ = \xi(\tau_j,j)$ for the physical state just
before and just after jump $j$. By~\eqref{eq:FG}, condition~(ii) means
that jump $j$ is  {triggered} by a guard $i_j \in A_{\sigma_{j-1}}(\xi_j^-,\mu)$ that
is active just before the jump:
\begin{equation}\label{eq:reset}
\xi_j^+ = R_{\sigma_{j-1},i_j}(\xi_j^-,\mu), \qquad \sigma_j = \nu(\sigma_{j-1},i_j).
\end{equation}
We call $s = (J;\, i_1,\dots,i_J)$ {a} {jump structure} of the solution.
Together with the initial mode, it determines the mode
sequence $(\sigma_0,\dots,\sigma_J)$.
Since the triggering guard is active, $\gamma_{\sigma_{j-1},i_j}(\xi_j^-,\mu) \le 0$ and
$\dot\gamma_{\sigma_{j-1},i_j}(\xi_j^-,\mu) \le 0$. If jump $j$ follows a flow interval of
positive length, then {$\phi(\tau_j,j-1) = (\xi_j^-,\sigma_{j-1})$} also belongs to the flow set
{$C_\mu$, by continuity and because $C_\mu$}
is closed, and the first inequality becomes an equality:
\begin{equation}\label{eq:guardzero}
\gamma_{\sigma_{j-1},i_j}(\xi_j^-,\mu) = 0.
\end{equation}
A solution with {initial state $(\xi_0,\sigma_0)$ and} distinct jump times in $(0,T)$ is therefore
characterized by the initial condition {$\xi(0,0) = \xi_0$}, the
flow equation in~\eqref{eq:flow}, the reset~\eqref{eq:reset} and the guard condition
\eqref{eq:guardzero}. The state stays in the flow set
during flows, and $\dot\gamma_{\sigma_{j-1},i_j}(\xi_j^-,\mu) \le 0$ at jumps.

\subsection{Problem Setting}
\label{sec:problem}

We assume that the modes $\Sigma$, the guard index sets $I(\sigma)$, the
mode transition map $\nu$ and the output map $h$ are known,
and that the output depends only on the physical variables,
$y = h(\xi)$. The vector fields $f_\sigma(\xi,\mu)$, the guard functions
$\gamma_{\sigma,i}(\xi,\mu)$ and the reset maps $R_{\sigma,i}(\xi,\mu)$ are known up to the
parameter $\mu \in \mathcal{M}$, where $\mathcal{M}$ is a known set. This gives a
known family $\{\mathcal{H}_\mu\}_{\mu \in \mathcal{M}}$ of hybrid systems.

We consider a solution $\phi^\star = (\xi^\star,\sigma^\star)$ of $\mathcal{H}_{\mu^\star}$ on
$[0,T]$, where $\mu^\star \in \mathcal{M}$ is unknown. This solution has $J^\star$
jumps, {which occur} at times $\tau_1^\star \le \cdots \le \tau_{J^\star}^\star$ and {are} triggered by the guards
$i_1^\star,\dots,i_{J^\star}^\star$; its mode sequence is $(\sigma_0^\star,\dots,\sigma_{J^\star}^\star)$.  The initial physical state $\xi^\star(0,0) = \xi_0$ and the
initial mode $\sigma_0^\star$ are known. The number of jumps $J^\star$, the jump times, the
triggering guards and the mode sequence are unknown. We pose a forward problem, in
which the parameter is known, and an inverse problem, in which the parameter is identified
from data.

\begin{problem}[Forward problem]\label{prob:forward}
Given the parameter $\mu^\star$, determine the jump structure $s^\star = (J^\star;\, i_1^\star,\dots,i_{J^\star}^\star)$,
and hence the mode sequence $(\sigma_0^\star,\ldots,\sigma_{J^\star}^\star)$, and compute the jump times $\tau_1^\star,\ldots,\tau_{J^\star}^\star$
and the trajectory $\xi^\star$.
\end{problem}

In the inverse problem, the parameter $\mu^\star$ is unknown, and the output
is sampled at times $0 \le t_1 < \cdots < t_K \le T$:
\begin{equation}\label{eq:data}
y_k = h\big(\xi^\star(t_k,j_k^\star)\big) + \zeta_k, \qquad k = 1,\dots,K,
\end{equation}
where $j_k^\star \in \{0,\dots,J^\star\}$ and $\zeta_k$ is zero-mean Gaussian
measurement noise, with $\mathbb{E}\,\lVert \zeta_k\rVert_2^2 = \varsigma^2$. Only the output is
measured.

\begin{problem}[Inverse problem]\label{prob:inverse}
Given the data $\{(t_k,y_k)\}_{k=1}^K$, determine the
{jump structure $s^\star$, and hence}
the mode sequence $(\sigma_0^\star,\dots,\sigma_{J^\star}^\star)$,
and estimate the parameter $\mu^\star$, the jump times $\tau_1^\star,\dots,\tau_{J^\star}^\star$
and the trajectory $\xi^\star$.
\end{problem}

When $\mu^\star$
is known and no data are used, Problem~\ref{prob:inverse} reduces to
Problem~\ref{prob:forward}.
Theorem~\ref{thm:main} provides error bounds for the forward problem in terms of the computable defect,
and Corollary~\ref{cor:inverse} extends it to the inverse problem. A surrogate model solves the forward problem for a
whole set of parameters at once.

\begin{problem}[Surrogate model]\label{prob:surrogate}
Let $\mathcal{M}' \subset \mathcal{M}$ be a set of parameters such that the
system $\mathcal{H}_\mu$ has, for every $\mu \in \mathcal{M}'$, a unique
solution $\phi_\mu = (\xi_\mu,\sigma_\mu)$ on $[0,T]$ from
$(\xi_0,\sigma_0^\star)$, and all these solutions have the same jump
structure. Construct maps $\mu \mapsto \tau(\mu)$ and $(t,j,\mu) \mapsto \hat\xi(t,j;\mu)$ that
approximate the jump times and $\xi_\mu$ for all $\mu \in \mathcal{M}'$.
\end{problem}

Section~\ref{sec:parametric} addresses Problem~\ref{prob:surrogate} with
networks that take $\mu$ as an additional input.

%% file: sections/03_method.tex
\section{Physics-Informed Neural Networks for Hybrid Systems}
\label{sec:pinn}

\begin{figure}[t]
\centering
\includegraphics[width=\textwidth]{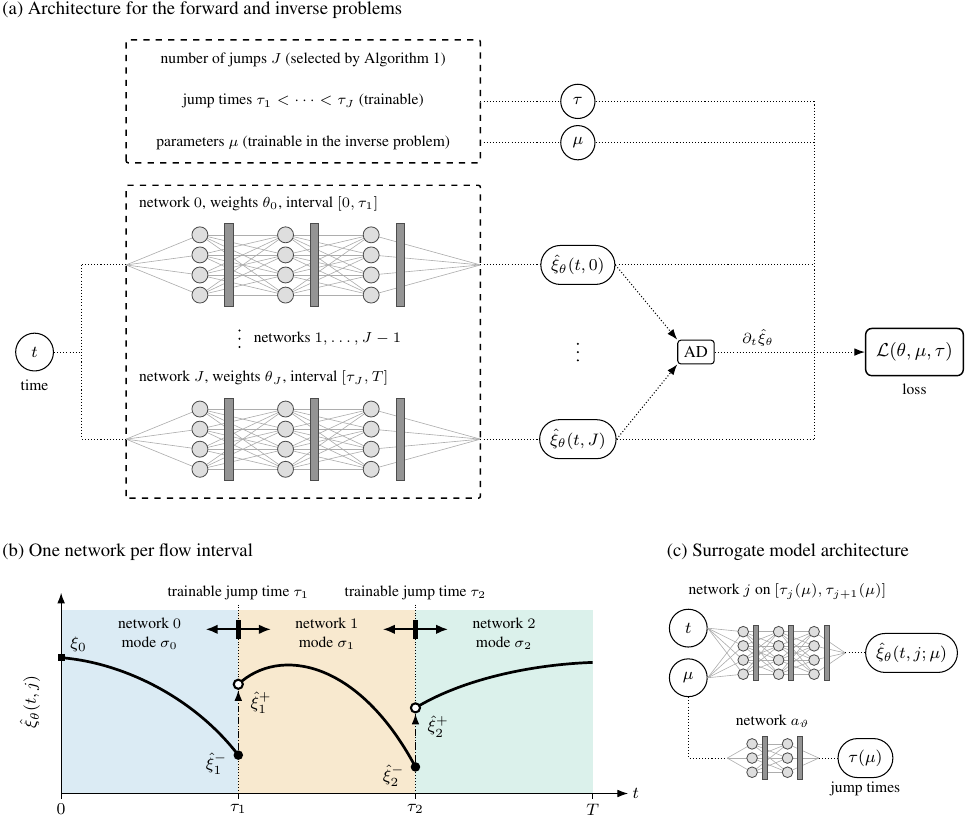}
\caption{PINN for a hybrid system. (a) Architecture for the forward and inverse problems
with time as the only input; the time derivative of the output is obtained by automatic differentiation (AD).
(b) One network per flow interval, where interval $[\tau_j,\tau_{j+1}]$ is in mode $\sigma_j$,
and the jump times $\tau_j$ are trainable. (c) Surrogate model architecture where each
network also takes the parameter $\mu$ as an input, and a small network $a_\vartheta$ gives the
jump times $\tau(\mu)$.}
\label{fig:pinn}
\end{figure}

A physics-informed neural network (PINN) approximates the solution of a
differential equation by a network that is trained to fit the data and
to satisfy the physics of the system simultaneously \citep{raissi2019physics}.
Neural networks are smooth approximators of functions. However, the
solutions of $\mathcal{H}_\mu$ are not smooth:
they are discontinuous at jump times that are themselves unknown. We
therefore design a discontinuity-aware physics-informed neural network
for hybrid dynamical systems and call it the hybrid-time PINN (HT-PINN),
shown in Fig.~\ref{fig:pinn}.

\subsection{One Network per Flow Interval}
\label{sec:networks}

For a given jump structure $s = (J;\,i_1,\dots,i_J)$ (Section~\ref{sec:training}
describes how it is inferred), we use one fully connected network for each
of the $J+1$ flow intervals. Network $j \in \{0,\dots,J\}$ has $L$ layers
with trainable weights and biases as $\theta_j = \{W_\ell^{(j)}, b_\ell^{(j)}\}_{\ell=1}^{L}$.
It takes a time $t \in [\tau_j,\tau_{j+1}]$ as its only input and outputs
an approximation $\hat\xi_\theta(t,j) \in \mathbb{R}^{n_\xi}$ of the
physical variables on that interval. Its hidden layers are
\begin{equation}\label{eq:layers}
z^{(\ell)} = \tanh\big(W_\ell^{(j)}\, z^{(\ell-1)}\!+\!b_\ell^{(j)}\big),
\qquad \ell = 1,\dots,L\!-\!1,
\end{equation}
where $z^{(0)} = 2u-1$ is the network input, and $u=(t-\tau_j)/(\tau_{j+1}-\tau_j)\in[0,1]$ is
the normalized time on the interval (Section~\ref{sec:training}), and the output layer
$\hat\xi_\theta(t,j) = W_L^{(j)}  z^{(L-1)} + b_L^{(j)}$ is linear. The mode is
constant on each flow interval, with
$\sigma_0 = \sigma_0^\star$ and $\sigma_j = \nu(\sigma_{j-1},i_j)$. The
approximate solution is
\begin{equation}\label{eq:approx}
\hat\phi_\theta(t,j) = \big(\hat\xi_\theta(t,j),\,\sigma_j\big),
\qquad \theta = (\theta_0,\dots,\theta_J),
\end{equation}
for $t \in [\tau_j,\tau_{j+1}]$. The jump times
$\tau = (\tau_1,\dots,\tau_J)$ are trainable, like the {network parameters}.

In this architecture, each network represents a smooth piece of the solution, and
the discontinuity at $\tau_j$ is the switch from network $j-1$
to network $j$.
Since $t$ is the network input, the time derivative
$\partial_t\hat\xi_\theta(t,j)$ is computed by automatic
differentiation \citep{baydin2018automatic}. The jump times enter
the {loss} only through the times at which the
networks are evaluated {and through the normalized time}, so {the physics terms} are differentiable with respect
to $\tau$. Unlike in domain-decomposition PINNs \citep{jagtap2020conservative,jagtap2020extended,penwarden2023unified},
whose subdomains are fixed in advance, here both the number $J+1$ of networks and
their interfaces $\tau_j$ are unknown. The jump times are trained,
and the number of jumps is selected as described in Section~\ref{sec:training}.

\subsection{Physics-Informed Loss}
\label{sec:loss}

The {network parameters} $\theta$, the parameters $\mu$ and the jump times $\tau$ are
trained together by minimizing a loss with one term for the data and one
for each {of the four equalities that characterize a solution (Section~\ref{sec:solutions})}:
\begin{equation}\label{eq:loss}
\begin{aligned}
\mathcal{L}(\theta,\mu,\tau) = {}&\lambda_1\mathcal{L}_{\mathrm{data}}
  + \lambda_2\mathcal{L}_{\mathrm{flow}}
  + \lambda_3\mathcal{L}_{\mathrm{jump}}+ \lambda_4\mathcal{L}_{\mathrm{guard}}
  + \lambda_5\mathcal{L}_{\mathrm{init}},
\end{aligned}
\end{equation}
where the loss weights $\lambda_1,\dots,\lambda_5 \geq 0$ balance the terms.
In the forward problem $\mu=\mu^\star$ is fixed, no data is used, and $\lambda_1=0$.
In the inverse problem, all five terms are used and $\mu$ is trained.
Let $j_k\in\{0,\ldots,J\}$ be the index of the flow interval that contains the sampling time
$t_k$, that is the number of jump times $\tau_j\leq t_k$. We place $N_{\mathrm{c}}$
collocation points $t_{j,m} \in [\tau_j,\tau_{j+1}]$,
$m = 1,\dots,N_{\mathrm{c}}$, in each flow interval. The data and flow
terms are
\begin{equation}\label{eq:dataflow}
\begin{aligned}
\mathcal{L}_{\mathrm{data}} &= \frac{1}{K}\sum_{k=1}^{K}
  \big\lVert h\big(\hat\xi_\theta(t_k,j_k)\big) - y_k\big\rVert_2^2,\qquad
\mathcal{L}_{\mathrm{flow}} = \frac{1}{(J+1)N_{\mathrm{c}}}
  \sum_{j=0}^{J}\sum_{m=1}^{N_{\mathrm{c}}}
  \big\lVert e(t_{j,m},j)\big\rVert_2^2,
\end{aligned}
\end{equation}
where $e(t,j) = \partial_t\hat\xi_\theta(t,j)
- f_{\sigma_j}\big(\hat\xi_\theta(t,j),\mu\big)$ is the flow residual.

Writing
$\hat\xi_j^- = \hat\xi_\theta(\tau_j,j-1)$ and
$\hat\xi_j^+ = \hat\xi_\theta(\tau_j,j)$ for the states just before and
just after jump $j$, the jump and guard terms enforce \eqref{eq:reset} and
\eqref{eq:guardzero} as
\begin{equation}\label{eq:jumpguard}
\begin{aligned}
\mathcal{L}_{\mathrm{jump}} &= \sum_{j=1}^{J}
  \big\lVert \hat\xi_j^+ - R_{\sigma_{j-1},i_j}\big(\hat\xi_j^-,\mu\big)\big\rVert_2^2,\qquad
\mathcal{L}_{\mathrm{guard}} = \sum_{j=1}^{J}
  \gamma_{\sigma_{j-1},i_j}\big(\hat\xi_j^-,\mu\big)^2,
\end{aligned}
\end{equation}
while the mode update $\sigma_j = \nu(\sigma_{j-1},i_j)$ holds by
construction. Finally, $\mathcal{L}_{\mathrm{init}}
= \lVert \hat\xi_\theta(0,0) - \xi_0\rVert_2^2$ {penalizes deviations from} the known initial state
$\xi_0$.

The candidate solution must stay in the flow set,
$\gamma_{\sigma_j,i}(\hat\xi_\theta(t,j),\mu) \ge 0$ for all
$t \in [\tau_j,\tau_{j+1}]$ and $i \in I(\sigma_j)$ (flow-set condition). The triggering
guard must be {approached from the flow set}, $\dot\gamma_{\sigma_{j-1},i_j}(\hat\xi_j^-,\mu)
\le 0$ (jump-set condition). We verify these conditions after training as discussed in Section~\ref{sec:defect}.
This verification is part of our
method.

\subsection{\texorpdfstring{{Candidates and Their Defect}}{Candidates and Their Defect}}
\label{sec:defect}

A \emph{candidate} $\hat\phi=(\hat\xi,\sigma)$ consists of a jump structure $(J;\,i_1,\dots,i_J)$, jump times $0=\tau_0\le\tau_1\le\dots\le\tau_J\le\tau_{J+1}=T$ and continuously differentiable arcs $\hat\xi(\cdot,j)$ on $[\tau_j,\tau_{j+1}]$, with $i_j\in I(\sigma_{j-1})$, $\sigma_0=\sigma_0^\star$ and $\sigma_j=\nu(\sigma_{j-1},i_j)$.
We measure how much a
candidate violates each of the six conditions that characterize a solution
of $\mathcal{H}_\mu$ with initial state
$(\xi_0, \sigma_0^\star)$:
\begin{equation}
\begin{aligned}
&\delta_{\mathrm{init}} = \big\lVert \hat\xi(0,0) - \xi_0\big\rVert_2, \qquad
&&\delta_{\mathrm{flow}} = \sum_{j=0}^{J} \int_{\tau_j}^{\tau_{j+1}}
  \big\lVert e(t,j)\big\rVert_2 \,\mathrm{d}t, \\
&\delta_{\mathrm{jump}} = \max_{1 \le j \le J}
  \big\lVert \hat\xi_j^+ - R_{\sigma_{j-1},i_j}(\hat\xi_j^-, \mu)\big\rVert_2, \qquad
&&\delta_{\mathrm{guard}} = \max_{1 \le j \le J}
  \big|\gamma_{\sigma_{j-1},i_j}(\hat\xi_j^-, \mu)\big|, \\
&\delta_C = \max_{i,\,  j,\,  t}
  \big[-\gamma_{\sigma_j,i}(\hat\xi(t,j), \mu)\big]_+, \qquad
&&\delta_D = \max_{1 \le j \le J}
  \big[\dot\gamma_{\sigma_{j-1},i_j}(\hat\xi_j^-, \mu)\big]_+,
\end{aligned}
\label{eq:defects}
\end{equation}
where $[a]_+ = \max\{a, 0\}$, $i\in I(\sigma_j)$ and $t\in[\tau_j, \tau_{j+1}]$. We define the defect of the candidate as the largest of these six
defect components:
\begin{equation}
\delta_\mu(\hat\phi) = \max\{\delta_{\mathrm{init}}, \delta_{\mathrm{flow}},
\delta_{\mathrm{jump}}, \delta_{\mathrm{guard}}, \delta_C, \delta_D\}.
\label{eq:defect}
\end{equation}
\paragraph{Acceptance test:} A trained candidate $\hat\phi_\theta$ is accepted if its defect
is below a tolerance, $\delta_\mu(\hat\phi_\theta)\leq \delta_{\mathrm{tol}}$, and its
root-mean-square data misfit is below a tolerance set by the noise level $\varsigma$ as
$\mathcal{L}_{\mathrm{data}}^{1/2}\le\max(\kappa\varsigma,r_{\min})$. Here $\kappa>1$ is needed because the exact solution itself has a misfit of about $\varsigma$, and $r_{\min}>0$ replaces $\kappa\varsigma$ when the data have no noise.

\subsection{Training of the Physics-Informed Neural Network and Structure Inference}
\label{sec:training}

For a given jump structure, the loss \eqref{eq:loss} is minimized over
$(\theta,\mu,\tau)$ (over $(\theta,\tau)$ in the forward problem) by gradient-based optimization, with the jump times
{$0 < \tau_1 < \cdots < \tau_J < T$}. Algorithm~\ref{alg:structure} summarizes
our approach, where we increase the number of jumps and stop at the smallest
number of jumps for which the trained candidate passes the acceptance test
based on its defect and data misfit.

\paragraph{1. Parameterization:} The jump times are ordered through trainable logits $\alpha\in\mathbb{R}^{J+1}$, the lengths of the flow intervals are
\begin{equation*}
  \bigl(\tau_1-\tau_0,\ \tau_2-\tau_1,\ \dots,\ \tau_{J+1}-\tau_J\bigr) = T\,\operatorname{softmax}(\alpha),
\end{equation*}
so that $0<\tau_1<\dots<\tau_J<T$ for every $\alpha$.
Network~$j$ receives the normalized time $u$ of~\eqref{eq:layers}.
Its time derivative $\partial_t\hat\xi_\theta(t,j)$ is the derivative of the network with respect to $u$, divided by $\tau_{j+1}-\tau_j$. The collocation points are fixed in the normalized time, $t_{j,m}=\tau_j+u_m(\tau_{j+1}-\tau_j)$ with $u_m=(m-\tfrac12)/N_{\mathrm c}$, so they move with the jump times, and the flow, jump, guard and initial terms are differentiable functions of~$\alpha$.

\paragraph{2. Weights and optimizer:} We normalize the data term by the noise level $\lambda_1=1/\max(\varsigma,\varsigma_{\min})^2$ with $\varsigma_{\min}>0$%
, so that $\lambda_1\mathcal{L}_{\mathrm{data}}\approx1$ for a fit at the noise level.
We set $\lambda_2=\dots=\lambda_5=\lambda_{\mathrm{phys}}$. The loss is minimized in three stages: Adam~\citep{kingma2015adam} with an exponentially decaying learning rate; then L-BFGS~\citep{liu1989limited} with a strong Wolfe line search, on all variables; and finally L-BFGS on $(\theta,\mu)$ with the jump times fixed.

\paragraph{3. Initial jump times and candidate selection:} Gradient steps move the jump times only locally, so they should start near the jumps. We train one candidate
for each jump structure, from one initialization. For a candidate with $J$ jumps, we split the samples into $J+1$ groups of consecutive
sampling times, fit a quadratic function to each group by least squares, and take the split with the smallest total misfit, which dynamic
programming finds exactly. A group that contains a jump in the data is fitted poorly, so the best split places its boundaries near the jumps.
For the forward problem, which has no data, the initial jump times are equally spaced in $(0,T)$.

For $J=0,1,\dots,J_{\max}$, every admissible guard sequence $(i_1,\dots,i_J)$, that is, one with $i_j\in I(\sigma_{j-1})$ for every~$j$, gives a jump structure, for which we train one candidate. The search stops at the first~$J$ for which a trained candidate passes the test and returns the passing candidate with the smallest
defect.

\begin{algorithm}[t]
\caption{Structure inference and training for the forward problem (Problem~\ref{prob:forward}) and the inverse problem (Problem~\ref{prob:inverse})}
\label{alg:structure}
\begin{algorithmic}[1]
\Require  $\xi_0$, $\sigma_0^\star$; $J_{\max}$; $\delta_{\mathrm{tol}}$, $\kappa$, $r_{\min}$, (forward problem: $\mu^\star$), (inverse problem: data $\{(t_k,y_k)\}_{k=1}^K$ with noise level $\varsigma$)
\For{$J=0,1,\dots,J_{\max}$}
  \State compute initial jump times by segmenting the data into $J+1$ groups (equally spaced in forward problem)
  \For{each admissible guard sequence $(i_1,\dots,i_J)$}
    \State set $\sigma_0=\sigma_0^\star$ and $\sigma_j=\nu(\sigma_{j-1},i_j)$, $j=1,\dots,J$
    \State minimize \eqref{eq:loss} over $(\theta,\mu,\alpha)$ ($\mu$ fixed in the forward problem)
    \State evaluate the defect $\delta_\mu(\hat\phi_\theta)$ of \eqref{eq:defect} and the misfit $\mathcal{L}_{\mathrm{data}}^{1/2}$
  \EndFor
  \If{a candidate has $\delta_\mu(\hat\phi_\theta)\le\delta_{\mathrm{tol}}$ and $\mathcal{L}_{\mathrm{data}}^{1/2}\le\max(\kappa\varsigma,r_{\min})$ (forward problem: defect only)}
    \State \Return the accepted candidate with the smallest defect: $J$, $(i_1,\dots,i_J)$, $\tau$, $\mu$, $\hat\phi_\theta$
  \EndIf
\EndFor
\State \Return ``no structure with at most $J_{\max}$ jumps is accepted''
\end{algorithmic}
\end{algorithm}

\subsection{Transfer Learning and Surrogate Models}
\label{sec:parametric}
When the same system is identified repeatedly, we use transfer learning. From data sets with different parameters, the network, the jump times
and the parameter identified from one data set initialize the training on the next one.

A surrogate (Problem~\ref{prob:surrogate}) gives the solutions for all parameters in~$\mathcal{M}'$ by a set of neural networks.
On~$\mathcal{M}'$, all solutions share one jump structure~$s$, which can be found by solving the forward problem (Problem~\ref{prob:forward}) with Algorithm~\ref{alg:structure} at one parameter in~$\mathcal{M}'$. We fix~$s$ and make the parameter an input of the networks (Figure~\ref{fig:pinn}(c)), as for smooth problems \citep{haghighat2021physics}. The jump times become functions of~$\mu$, given by an additional small network~$a_\vartheta$ with weights~$\vartheta$ as
\begin{equation*}
  \bigl(\tau_1(\mu)-\tau_0,\ \dots,\ \tau_{J+1}-\tau_J(\mu)\bigr)=T\,\operatorname{softmax}\bigl(a_\vartheta(\mu)\bigr),
\end{equation*}
and network~$j$ maps $(u,\mu)$ to $\hat\xi_\theta(t,j;\mu)$, where $u$ is the normalized time on $[\tau_j(\mu),\tau_{j+1}(\mu)]$. The flow, jump, guard and initial terms of~\eqref{eq:loss} are averaged over training parameters $\mu_1,\dots,\mu_P\in\mathcal{M}'$ and minimized over $(\theta,\vartheta)$ with no data used. For each fixed $\mu\in\mathcal{M}'$, the trained surrogate is a candidate (Section~\ref{sec:defect}), so its defect~$\delta_\mu$ can be evaluated for each parameter.

%% file: sections/04_theory.tex
\section{Theoretical Guarantees}
\label{sec:theory}

This section gives the guarantees related to the defect~\eqref{eq:defect}.
Proposition~\ref{prop:zero} states that a candidate with zero defect is
a solution, and that every solution with distinct jump times has zero
defect. Theorem~\ref{thm:main} states that a candidate with a small
enough defect has the correct jump structure, and that its jump times
and trajectory differ from the true ones by at most a constant times the
defect. Corollary~\ref{cor:inverse} gives the stability and consistency
guarantees in the inverse problem. Proofs are in
Appendix~\ref{app:proofs}.

\begin{proposition}[Zero defect characterizes solutions]
\label{prop:zero}
Let {Assumption~\ref{ass:regularity} hold and let} $\mu \in \mathcal{M}$. (a) A candidate with $\delta_\mu(\hat\phi) = 0$ is
a solution of $\mathcal{H}_\mu$ on $[0, T]$ with initial state
$(\xi_0, \sigma_0^\star)$ whose $j$-th jump is triggered by guard $i_j$.
(b) Conversely, every solution of $\mathcal{H}_\mu$ on $[0, T]$ with initial
state $(\xi_0, \sigma_0^\star)$ and distinct jump times in $(0, T)$ is a
candidate with zero defect.
\end{proposition}

\begin{definition}[Regular solution]
\label{def:regular}
A solution $\phi$ of $\mathcal{H}_\mu$ on
$[0, T]$ with jump times $\tau_j$ and triggering guards $i_j$ is
\emph{regular} if $0 < \tau_1 < \cdots < \tau_J < T$ and:
\begin{enumerate}[label=(\roman*), wide=0pt]
\item between jumps, the state stays outside the jump set:
$\phi(t, j) \notin D_\mu$ for all $(t, j) \in \dom\phi$ with
$t < \tau_{j+1}$, and $\phi(T, J) \notin D_\mu$;
\item each jump is triggered by a single guard, which is
crossed transversally: for $j = 1, \ldots, J$,
\[
A_{\sigma_{j-1}}(\xi_j^-, \mu) = \{i_j\}, \qquad
\dot\gamma_{\sigma_{j-1},i_j}(\xi_j^-, \mu) < 0.
\]
\end{enumerate}
\end{definition}

In practice, the defect of a trained candidate is small but not zero.
Theorem~\ref{thm:main} covers this case when the true solution is a regular solution.

\begin{theorem}[Structure recovery and error bounds]
\label{thm:main}
Let Assumption~\ref{ass:regularity} hold and let $\phi^\star$ be a regular
solution of $\mathcal{H}_{\mu^\star}$ on $[0, T]$ with initial state
$(\xi_0, \sigma_0^\star)$. There exist constants $\bar\delta > 0$
and $c \ge 1$, depending only on $\mathcal{H}_{\mu^\star}$ and $\phi^\star$,
such that every candidate $\hat\phi$ with defect
$\delta := \delta_{\mu^\star}(\hat\phi) \le \bar\delta$ satisfies:
\begin{enumerate}[label=(\roman*), wide=0pt]
\item \emph{Structure:} $J = J^\star$ and $i_j = i_j^\star$ for all $j$;
hence $\hat\phi$ has the mode sequence of $\phi^\star$.
\item \emph{Jump times:} $|\tau_j - \tau_j^\star| \le c\,\delta$~for $j = 1, \ldots, J^\star$.
\item \emph{Trajectory:} $\lVert \hat\xi(t, j) - \xi^\star(t, j)\rVert_2 \le c\,\delta$
for all $j$ and all
$t \in [\tau_j, \tau_{j+1}] \cap [\tau_j^\star, \tau_{j+1}^\star]$.
\end{enumerate}
\end{theorem}

\begin{assumption}[Identifiability]
\label{ass:ident}
There is $J_{\max} \ge J^\star$ such
that the following holds. If $\mu \in \mathcal{M}$ and
$\phi = (\xi, \sigma)$ is a solution of $\mathcal{H}_\mu$ on $[0, T]$ with
initial state $(\xi_0, \sigma_0^\star)$ and at most
$J_{\max}$ jumps that reproduces the noise-free samples, then $\mu = \mu^\star$.
{Here, $\phi$ reproduces the noise-free samples if for every $k$ there is
$j$ with $(t_k, j) \in \dom\phi$ and
$h(\xi(t_k, j)) = h(\xi^\star(t_k, j_k^\star))$.}
\end{assumption}

\begin{corollary}[Inverse problem]
\label{cor:inverse}
Let Assumption~\ref{ass:regularity} hold,
$\mathcal{M}$ be compact, $\phi^\star$ be {a} regular solution, and
$\mathcal{X} \subset \mathbb{R}^{n_\xi}$ be compact.
{Then, with $\bar\delta$ and $c$ from Theorem~\ref{thm:main}, there is
a constant}
$L_{\mathcal{M}} > 0$ such that,
for candidates $\hat\phi$ with values in $\mathcal{X}$ and parameters
$\mu \in \mathcal{M}$:
\begin{enumerate}[label=(\alph*), wide=0pt]
\item \emph{Stability.} If
$\varepsilon := \delta_\mu(\hat\phi) + L_{\mathcal{M}}\,\lVert \mu - \mu^\star\rVert_2
\le \bar\delta$, then (i)--(iii)
of Theorem~\ref{thm:main} hold with $\delta$ replaced by $\varepsilon$.
\item \emph{Consistency.} Let Assumption~\ref{ass:ident} hold and let the
data be noise-free. If candidates $\hat\phi^n$ with at most $J_{\max}$
jumps and parameters $\mu^n \in \mathcal{M}$ satisfy
$\delta_{\mu^n}(\hat\phi^n) \to 0$ and
$\mathcal{L}_{\mathrm{data}}(\hat\phi^n) \to 0$, then
$\mu^n \to \mu^\star$, and for all large $n$ the candidates have
the jump structure of $\phi^\star$, with jump times and arcs that
converge to those of $\phi^\star$ in the sense of
Theorem~\ref{thm:main}~(ii)--(iii).
\end{enumerate}
\end{corollary}

%% file: sections/05_experiments.tex
\section{Numerical Experiments}
\label{sec:experiments}

We test the proposed HT-PINN on two examples. The first is the bouncing ball of Example~\ref{ex:ball}, for which we solve the forward problem (Section~\ref{sec:exp-forward}), the inverse problem (Section~\ref{sec:exp-inverse}) and study transfer learning and a parametric surrogate model (Section~\ref{sec:exp-transfer}).
The second example, in Section~\ref{sec:exp-pin}, is a robotic disassembly task simulated in
MuJoCo~\citep{todorov2012mujoco}, in which a pin that sticks and slips is pulled out of a press fit.
The details of the experiments and additional results are in Appendices~\ref{app:numerics} and~\ref{app:pin}.

\subsection{Bouncing Ball}
\label{sec:exp-setup}

The ball is dropped from rest at the height $q_0=1$~m, with $g=9.81$~m/s$^2$ and the restitution coefficient of the floor
$\mu^\star=0.8$. For a horizon of $T=2$~s, the exact solution has $J^\star=3$ impacts, at the times
$  \tau^\star=(0.4515,\ 1.1740,\ 1.7519)~\mathrm{s}$.
Table~\ref{tab:settings} lists the settings of the ball experiments.

In the inverse problem, only the height is measured, $h(\xi)=q$. It is sampled at $K=40$ times drawn uniformly at random in $[0,T]$, with Gaussian noise of standard deviation $\varsigma=5$~cm. The velocity and the impacts are not measured.

Each flow interval has its own neural network, so a candidate with $J=3$ jumps has $4749$ trainable parameters.
The ball has one guard, so there is one jump structure, and hence one candidate for each number of jumps $J$.
Algorithm~\ref{alg:structure} trains these candidates in the order $J=0,1,\ldots$ and returns the first accepted candidate that passes the acceptance test.

\begin{table}[!htb]
\centering\small
\caption{{Settings of the bouncing ball experiments}.}
\label{tab:settings}
\begin{tabular}{@{}ll@{}}
\toprule
System & $g=9.81$~m/s$^2$, $\xi_0=(1~\mathrm{m},0)$, $\mu^\star=0.8$, $T=2$~s, $\mathcal{M}=[0.3,1]$ \\
Data & $K=40$ points at uniform random times, noise with standard deviation $\varsigma=5$~cm \\
Networks & one per flow interval, two hidden layers of 32 tanh neurons \\
Collocation & $N_{\mathrm c}=64$ points per flow interval \\
Loss weights & $\lambda_1=1/\max(\varsigma,\varsigma_{\min})^2=400$~m$^{-2}$ with $\varsigma_{\min}=1$~mm; $\lambda_2=\dots=\lambda_5=\lambda_{\mathrm{phys}}=10^4$ \\
Optimizer & three stages: Adam for $3000$ steps, with the learning rate decaying from $5\times10^{-3}$ to $10^{-4}$; \\
          & then L-BFGS for at most $2000$ iterations; then L-BFGS for at most $1000$ iterations \\
Initialization & $\mu=0.5$; jump times from the segmentation of the data (forward problem: equally spaced) \\
Structure search & $J=0,1,\dots,J_{\max}$ with $J_{\max}=6$ \\
Acceptance test & $\delta_{\mathrm{tol}}=10^{-2}$, $\kappa=1.5$, $r_{\min}=2$~mm \\
\bottomrule
\end{tabular}
\end{table}

The defect is evaluated on $4000$ points per flow interval, in the units m, m/s and s. We report three errors with respect to the exact solution:
\begin{equation*}
  e_\mu=|\hat\mu-\mu^\star|,\qquad
  e_\tau=\max_{j}\,|\hat\tau_j-\tau_j^\star|,\qquad
  e_\xi=\max_{j}\,\sup_{t}\,\bigl\lVert \hat\xi(t,j)-\xi^\star(t,j)\bigr\rVert_2,
\end{equation*}
where $\hat\mu$, $\hat\tau_j$ and $\hat\xi$ are the parameter, the jump times and the trajectory of the trained candidate.
The reference estimator is least squares with the exact solution,
\begin{equation*}
  \mu_{\mathrm{LS}}=\arg\min_{\mu\in\mathcal{M}}\sum_{k=1}^{K}\bigl(q_\mu(t_k)-y_k\bigr)^2,
\end{equation*}
where $q_\mu$ is the height of the solution $\xi_\mu$ of $\mathcal{H}_\mu$ from the initial state $(\xi_0,\sigma_0^\star)$. This estimator needs a solver with event detection.

\subsubsection{Forward Problem}
\label{sec:exp-forward}

\begin{figure}[!htb]
\centering
\includegraphics[width=\textwidth]{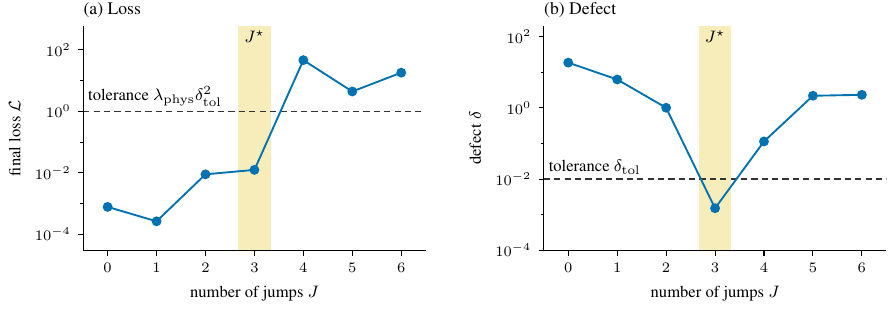}
\caption{{Forward problem.} (a) Final loss for each number of jumps $J$. Dashed line is $\lambda_{\text{phys}}\delta_{\text{tol}}^2=1$. (b) Defect $\delta$ of the trained
candidate for each number of jumps $J$. Dashed line is the tolerance $\delta_{\text{tol}}$ of the acceptance test.}
\label{fig:forward}
\end{figure}

In the forward problem (Problem~\ref{prob:forward}), $\mu=\mu^\star$ is known and no data are used ($\lambda_1=0$).
We train one candidate for each number of jumps $J=0,\dots,6$ from equally spaced initial jump times.
Figure~\ref{fig:forward} and Table~\ref{tab:forward} show the final loss and the defect of these candidates.

The loss is smallest for $J=1$. The candidates with $J=0$, $1$ and $2$ jumps have a smaller loss than the correct candidate with $J=3$.
With the values of Table~\ref{tab:settings}, $\lambda_{\text{phys}} \delta_{\text{tol}}^2=1$, so a term of the loss equals one when its residual
is as large as the tolerance $\delta_{\text{tol}}$ (dashed line in Fig.~\ref{fig:forward}(a)). However, the defect selects $J=3$ as it is the only candidate
whose defect is below the tolerance, $\delta=1.5\times 10^{-3}$.

\begin{table}[!htb]
\centering\small
\caption{{Forward problem:} Final loss and defect components of the trained candidate with $J$ jumps. }
\label{tab:forward}
\setlength{\tabcolsep}{5pt}
\input{tables/table_forward_sweep}
\end{table}

\subsubsection{Inverse Problem}
\label{sec:exp-inverse}

We now solve the inverse problem (Problem~\ref{prob:inverse}): from the $40$ noisy heights, find the number of impacts, their times, the restitution coefficient and the velocity. We repeat the experiment for five realizations of the sampling times and of the noise. Algorithm~\ref{alg:structure} stops at the first number of jumps with an accepted candidate. To show all candidates, we train them up to $J_{\max}=6$.

\begin{figure}[!htb]
\centering
\includegraphics[width=0.83\textwidth]{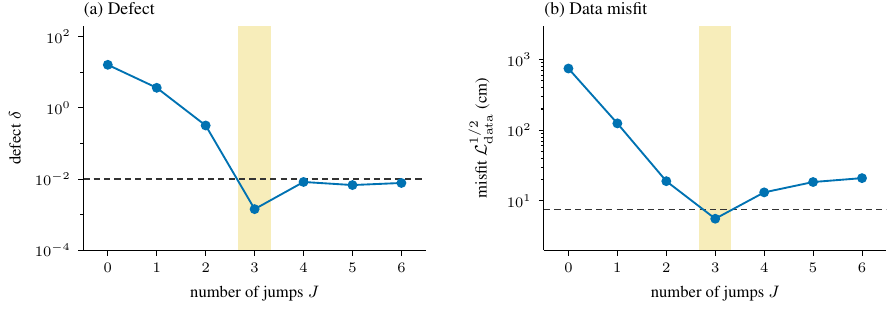}
\caption{Structure search in {the} inverse problem {(first noise realization)}. (a) Defect $\delta$ with the number of jumps $J$. {The dashed line} shows {the tolerance} $\delta_{\mathrm{tol}}$.  (b) Data misfit $\mathcal{L}_{\mathrm{data}}^{1/2}$ with the number of jumps $J$. {The dashed line} shows $\kappa\varsigma$. Only the candidate with $J=3$ (shaded) is below both tolerances.}
\label{fig:inverse-search}
\end{figure}

Figure~\ref{fig:inverse-search} shows the defect and the data misfit for each number of jumps in the first noise realization.
The candidates with too few jumps cannot fit the data as their misfit is $19$ to $750$~cm ({Table~\ref{tab:inverse-sweep} in Appendix~\ref{app:ball-settings}}).
The candidates with too many jumps lower the restitution coefficient to $0.74$, $0.68$ and $0.65$, so that the ball
bounces more often, and their impacts are at the wrong times. {Their defects are below the tolerance, but their misfits, $13$ to $21$~cm, are above $\kappa\varsigma=7.5$~cm.} Only the candidate with $J=3$ passes both tests, with
$\delta=1.4\times10^{-3}$ and a misfit of $5.6$~cm, and Algorithm~\ref{alg:structure} returns $J=3$.

\begin{figure}[!htb]
\centering
\includegraphics[width=\textwidth]{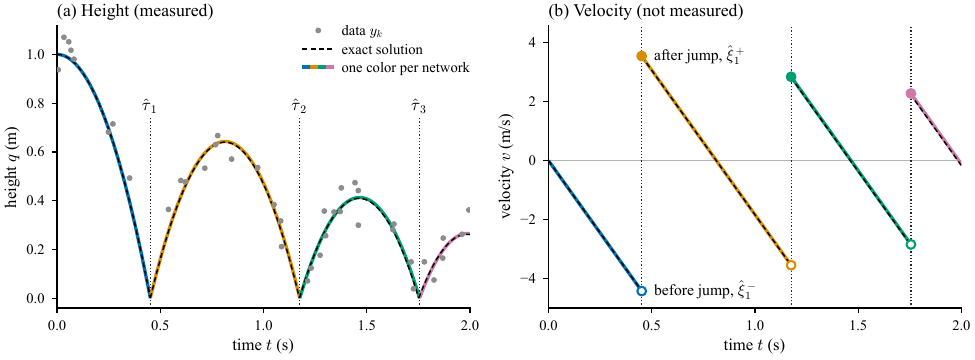}
\caption{Candidate returned by Algorithm~\ref{alg:structure} in the inverse problem for the first noise realization, $J=3$. (a) Measured heights, exact height (dashed) and  one color per network for HT-PINN with identified impact times $\hat\tau_j$ (dotted). (b) Velocity, which is not measured but identified with the states just before and just after each jump.}
\label{fig:inverse-trajectory}
\end{figure}

Figure~\ref{fig:inverse-trajectory} shows the candidate returned for the first realization. Its height and velocity follow the exact solution
through the scattered data. Over the five realizations, the relative $L^2$ error of the velocity is $16\%$ on average.

Table~\ref{tab:inverse} lists the five noise realizations. Algorithm~\ref{alg:structure} returns the correct structure in all of them. The error of the restitution coefficient is $e_\mu=(2.34\pm1.76)\times10^{-3}$ (mean $\pm$ standard deviation), and the error of the impact times is $e_\tau=(5.5\pm4.2)\times10^{-3}$~s. Least squares with the exact solution has the error $(2.2\pm1.7)\times10^{-3}$. The candidates of the correct structure pass the test, with $\delta\le2.7\times10^{-3}$.
{Appendix~\ref{app:ball-data} repeats the inverse problem with $10$ to $160$ samples and noise levels from $0$ to $10$~cm. Over its nine data settings, with five realizations each, no wrong structure is accepted; with $10$ samples, one of five realizations ends with no accepted structure.}

\begin{table}[!htb]
\centering\small
\caption{{Inverse problem with five noise realizations showing the candidate returned by Algorithm~\ref{alg:structure}}.}
\label{tab:inverse}
\setlength{\tabcolsep}{5pt}
\input{tables/table_inverse_main}
\end{table}

\begin{figure}[!htb]
\centering
\includegraphics[width=\textwidth]{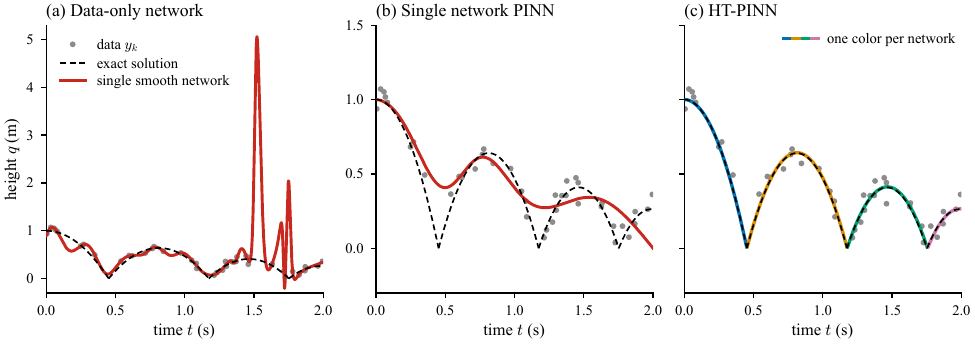}
\caption{Comparison of HT-PINNs with single smooth networks (the data-only network and physics-informed learning).}
\label{fig:baselines}
\end{figure}

Figure~\ref{fig:baselines} and Table~\ref{tab:baselines} compare the HT-PINN with two methods that represent the whole
trajectory by one smooth network to solve the inverse problem.

The data-only network has three hidden layers of $64$ tanh neurons and fits the data to predict the height and the velocity.
This model has ten minima, as it only fits the data. The second method is a single-network PINN with a compliant contact: a spring--damper with stiffness~$k$ replaces the rigid impact.
One network with the outputs $(q,v)$ is trained on the data, the initial condition and this smooth flow equation, with $\mu$ trainable.
We trained it for $k=10^4$~s$^{-2}$ with the weights $1$, $10^2$ and $10^4$ on the flow equation, and for $k=10^3$~s$^{-2}$
with the weight~$1$. The HT-PINN has $4749$ parameters, against $8513$ and
$8579$ for the two single networks. It identifies the restitution coefficient with $e_\mu=1.5\times10^{-3}$ and the impact times with
$e_\tau=3.6$~ms. The relative errors of its height and velocity are $0.75\%$ and $14\%$.

\begin{table}[!htb]
\centering\small
\caption{{Comparison of HT-PINNs with single smooth networks.} }
\label{tab:baselines}
\setlength{\tabcolsep}{4pt}
\input{tables/table_baselines_main}
\end{table}

\subsubsection{Transfer Learning and Parametric Surrogate}
\label{sec:exp-transfer}

We consider transfer learning (Section~\ref{sec:parametric}) when the same system is identified for different parameters. We generate new data sets with the restitution coefficients $\mu_{\mathrm{new}}\in\{0.76,0.78,0.82,0.84,0.86,0.88\}$ and three realizations of the sampling times and of the noise for each value, which gives $18$ data sets. In all of these data sets, the ball has three impacts. The base model is the candidate with $J=3$ identified from data with $\mu^\star=0.8$. The noise level is $\varsigma=1$~cm.

We evaluate each new data set in two ways. First, we train it from scratch as in Section~\ref{sec:exp-inverse}: the networks start from random weights, $\mu$ from $0.5$ and the jump times from the segmentation of the new data, and we use the three stages of Table~\ref{tab:settings}. Second, with transfer learning, the networks, the jump times and $\mu$ start from those of the base model, and we use only the two L-BFGS stages. In both cases, the training stops as soon as the candidate passes the acceptance test.

\begin{figure}[!htb]
\centering
\includegraphics{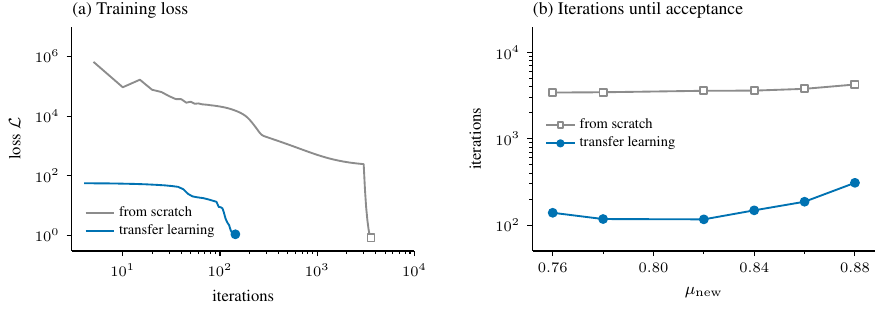}
\caption{{Transfer learning with $\varsigma=1$~cm. (a) Loss during the identification of one data set with $\mu_{\mathrm{new}}=0.84$, trained from scratch (solid grey line) and with transfer learning from the base model identified at $\mu^\star=0.8$ (solid blue line). Each curve ends when the candidate passes the acceptance test indicated by a marker. (b) Mean number of iterations needed for the acceptance test to pass for each restitution coefficient $\mu_{\mathrm{new}}$ of the new data.}}
\label{fig:transfer}
\end{figure}

Figure~\ref{fig:transfer}(a) shows the loss during the identification of one data set with $\mu_{\mathrm{new}}=0.84$. The candidate trained from scratch passes the acceptance test after $3574$ iterations, and the candidate trained with transfer learning after $144$ iterations. Figure~\ref{fig:transfer}(b) shows the number of iterations until acceptance for all values of~$\mu_{\mathrm{new}}$. On average over the accepted trainings, training from scratch needs $3662$ iterations and transfer learning $169$ iterations, about $22$ times fewer. With transfer learning, the number of iterations grows with the difference between $\mu_{\mathrm{new}}$ and $\mu^\star$.

\begin{figure}[!htb]
\centering
\includegraphics{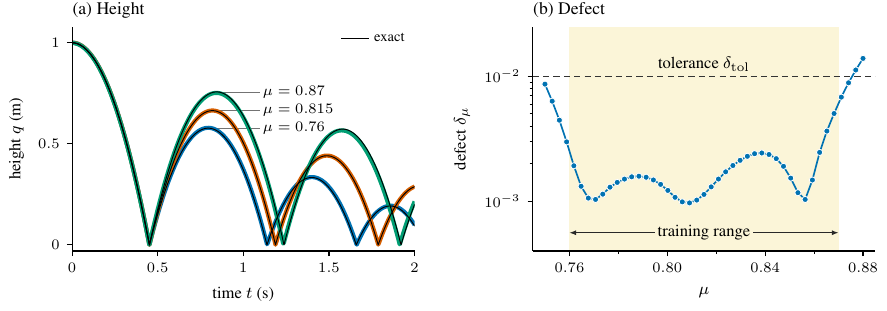}
\caption{{Parametric surrogate for $\mu\in\mathcal{M}'=[0.76,0.87]$. (a) Height of the ball for three values of $\mu$. The surrogate model is a wide colored line and the exact solution is a thin black line. (b) Defect $\delta_\mu$ of the surrogate at different values of~$\mu$. The band marks the training range $\mathcal{M}'$, and the dashed line is the tolerance $\delta_{\mathrm{tol}}$. }}
\label{fig:parametric}
\end{figure}

A surrogate solves the forward problem for a set of parameters at once (Problem~\ref{prob:surrogate}). We build the surrogate of Section~\ref{sec:parametric} for $\mu\in\mathcal{M}'=[0.76,0.87]$, where every solution has the jump structure with $J=3$ found in Section~\ref{sec:exp-forward}.
Figure~\ref{fig:parametric}(a) compares the height given by the surrogate with the exact solution for three values of~$\mu$.
Figure~\ref{fig:parametric}(b) shows the defect $\delta_\mu$ of the surrogate, which is evaluated without the exact solution. Appendix~\ref{app:ball-transfer} gives the base model and the networks.

\FloatBarrier
\subsection{Robotic Disassembly in MuJoCo: Extraction of a Press-Fitted Pin}
\label{sec:exp-pin}

The second example is the robotic disassembly task simulated in the MuJoCo physics engine~\citep{todorov2012mujoco}. For simplicity, we consider a simple task where a gantry
robot pulls a press-fitted pin out of its housing through an elastic puller. A hook is connected to the pin by a spring with stiffness $k=2000$~N/m and damping $c_{\mathrm d}=2$~N\,s/m as shown in
Fig.~\ref{fig:pin-setting}(a). The pin has a mass $m=50$~g and is held over the length $L_{\mathrm{fit}}=19.5$~mm by a fit that presses on it with the normal force $N=40$~N. The robot raises the hook at $20$~mm/s. The pin sticks until the spring force exceeds the static friction, slips, and
sticks again. The coefficients of static and kinetic friction set in MuJoCo are $\mu_s^\star=0.45$ and $\mu_k^\star=0.30$.  From noisy measurements of the deflection of a spring, we find how often a press-fitted pin sticks and slips, and whether its last slip ends in an arrest or in the exit
from the fit. We also estimate the jump times, the coefficients of static and kinetic friction, and the velocity of the pin, which is not measured.
Appendix~\ref{app:pin-model} describes the simulation.

\newsavebox{\pinmodes}
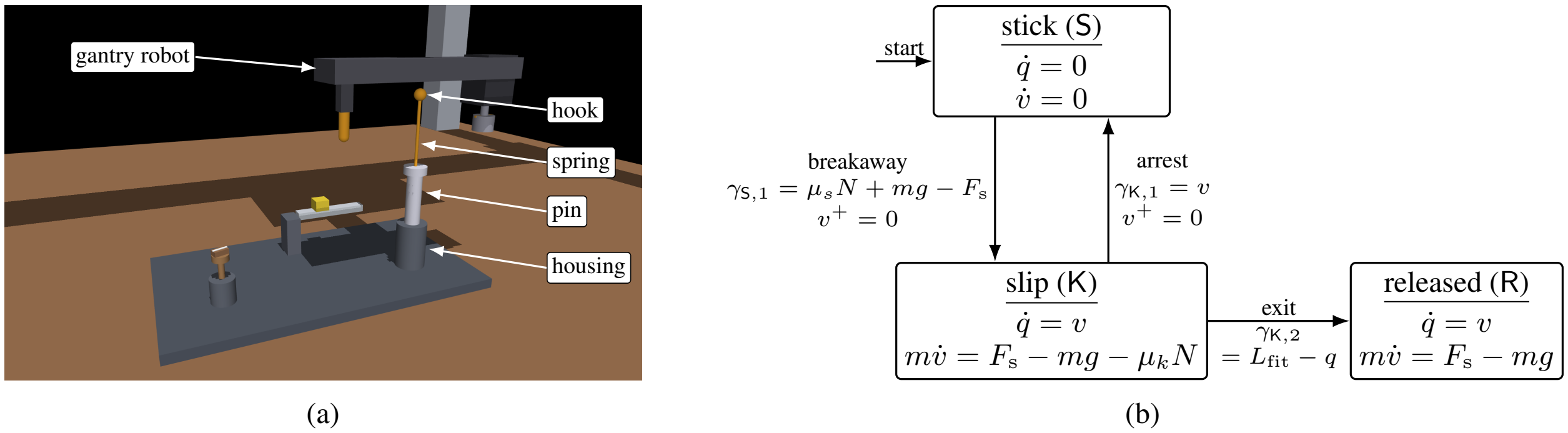
\begin{figure}[!htb]
\centering
\sbox{\pinmodes}{%
\begin{tikzpicture}[font=\footnotesize, line width=0.6pt,
    >={Latex[length=1.8mm, width=1.3mm]},
    mode/.style={draw, rounded corners=1.5pt, align=center, inner sep=2.5pt, minimum width=25mm},
    lab/.style={font=\scriptsize, align=center, inner sep=1.5pt}]
  \node[mode] (S) at (0,0)
    {\underline{stick ($\mathsf S$)}\\[2pt] $\dot q=0$\\ $\dot v=0$};
  \node[mode] (K) at (0,-2.75)
    {\underline{slip ($\mathsf K$)}\\[2pt] $\dot q=v$\\ $m\dot v=F_{\mathrm s}-mg-\mu_kN$};
  \node[mode, minimum width=21mm, anchor=west] (R) at ([xshift=15mm]K.east)
    {\underline{released ($\mathsf R$)}\\[2pt] $\dot q=v$\\ $m\dot v=F_{\mathrm s}-mg$};
  \draw[->] ([xshift=-6mm]S.west) -- node[lab, above] {start} (S.west);
  \draw[->] ([xshift=-6mm]S.south) -- node[lab, left] {breakaway\\ $\gamma_{\mathsf S,1}=\mu_sN+mg-F_{\mathrm s}$\\ $v^+=0$} ([xshift=-6mm]K.north);
  \draw[->] ([xshift=6mm]K.north) -- node[lab, right] {arrest\\ $\gamma_{\mathsf K,1}=v$\\ $v^+=0$} ([xshift=6mm]S.south);
  \draw[->] (K.east) -- node[lab, above] {exit} node[lab, below] {$\gamma_{\mathsf K,2}$\\ $=L_{\mathrm{fit}}-q$} (R.west);
\end{tikzpicture}}%
{\footnotesize
\begin{tabular*}{\linewidth}{@{}c@{\extracolsep{\fill}}c@{}}
  \begin{tikzpicture}[font=\scriptsize,
      tag/.style={fill=white, draw=black, text=black, line width=0.3pt, rounded corners=1pt, inner sep=1.5pt},
      pointer/.style={white, -{Latex[length=1.6mm, width=1.2mm]}, line width=0.6pt}]
    \node[inner sep=0, anchor=south west] (img) at (0,0)
      {\includegraphics[height=\ht\pinmodes]{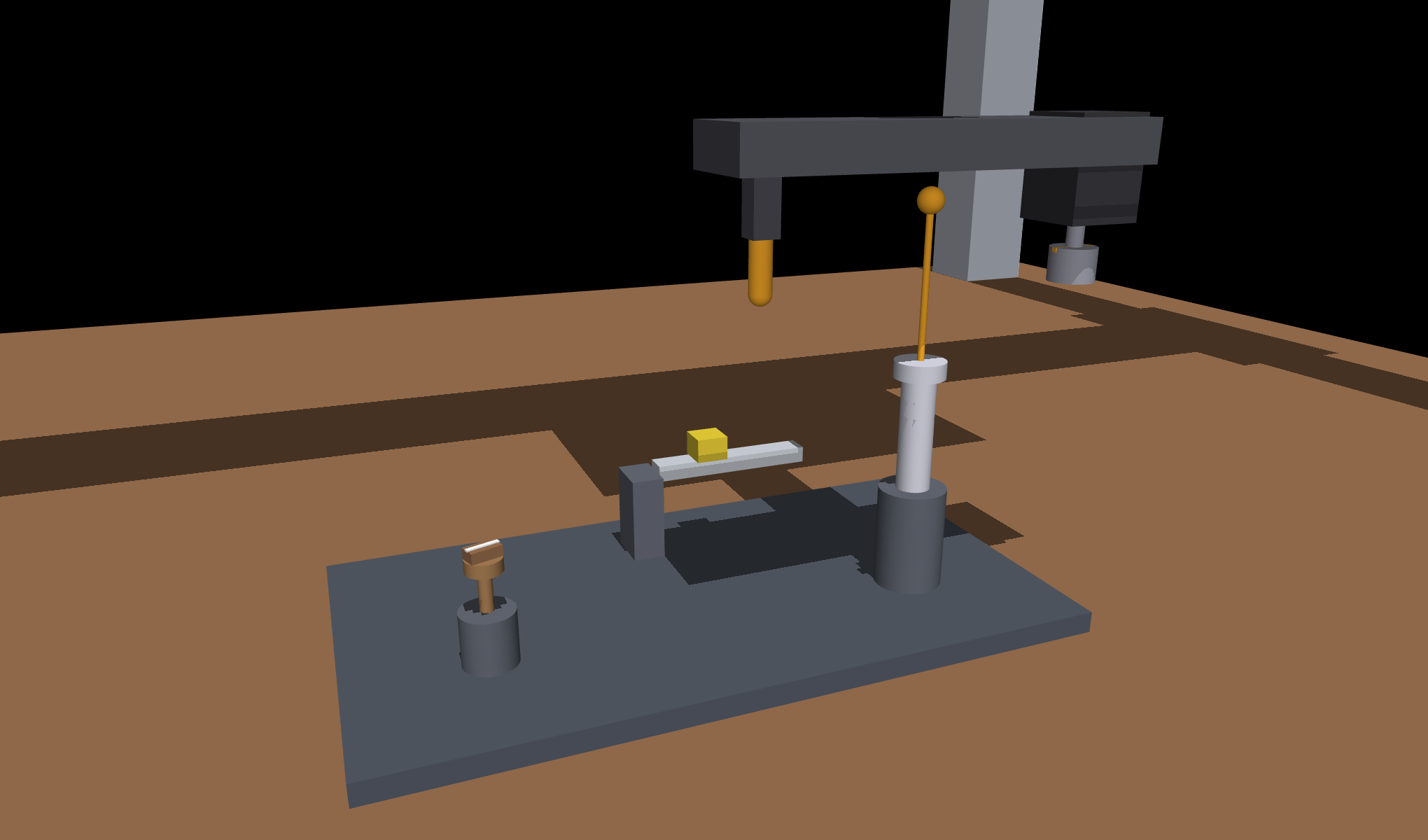}};
    \begin{scope}[x={(img.south east)}, y={(img.north west)}]
      \draw[pointer] (0.30,0.86) node[tag, anchor=east] {gantry robot} -- (0.49,0.83);
      \draw[pointer] (0.85,0.72) node[tag, anchor=west] {hook} -- (0.662,0.76);
      \draw[pointer] (0.85,0.58) node[tag, anchor=west] {spring} -- (0.652,0.63);
      \draw[pointer] (0.85,0.45) node[tag, anchor=west] {pin} -- (0.66,0.50);
      \draw[pointer] (0.85,0.30) node[tag, anchor=west] {housing} -- (0.665,0.35);
    \end{scope}
  \end{tikzpicture}
  & \usebox{\pinmodes}\\[1mm]
  (a) & (b)
\end{tabular*}}
\caption{{Extraction of a press-fitted pin.} (a) MuJoCo cell with the gantry robot pulling the pin out of its housing through the spring of an elastic puller. (b) Hybrid system~\eqref{eq:pin}, where a guard triggers a jump when it is active, $\gamma\le0$ and $\dot\gamma\le0$.}
\label{fig:pin-setting}
\end{figure}

Let $q$ be the lift of the pin from the seated position, and $v$ its velocity. Let $U(t)$ be the height of the hook, recorded by the robot and measured from the position at which the spring is unstretched with the pin seated. The spring force is $F_{\mathrm s}=k\,(U-q)+c_{\mathrm d}(\dot U-v)$, and the puller measures the deflection $y=U(t)-q$. The pin can have 3 modes: stuck (mode~$\mathsf S$), slips ($\mathsf K$) or has left the fit ($\mathsf R$):
\begin{equation}\label{eq:pin}
\mathsf S:\ \dot q=0,\ \ \dot v=0;\qquad
\mathsf K:\ \dot q=v,\ \ m\dot v=F_{\mathrm s}-mg-\mu_kN;\qquad
\mathsf R:\ \dot q=v,\ \ m\dot v=F_{\mathrm s}-mg,
\end{equation}
with the guards $\gamma_{\mathsf S,1}=\mu_sN+mg-F_{\mathrm s}$ (breakaway, $\mathsf S\to\mathsf K$), $\gamma_{\mathsf K,1}=v$ (arrest, $\mathsf K\to\mathsf S$) and $\gamma_{\mathsf K,2}=L_{\mathrm{fit}}-q$ (exit, $\mathsf K\to\mathsf R$), and mode~$\mathsf R$ has no guard as shown in Figure~\ref{fig:pin-setting}(b). The hybrid system modes and the conditions of the jumps are shown in Figure~\ref{fig:pin-setting}(b).
 The pin starts at rest in mode~$\mathsf S$. The parameter is the pair of friction coefficients $\mu=(\mu_s,\mu_k)\in\mathcal M=[0.2,0.8]\times[0.1,0.6]$, and the values set in MuJoCo are $\mu^\star=(\mu_s^\star,\mu_k^\star)=(0.45,0.30)$.

The pin has two guards in its slip mode: a slip ends in an arrest or in the exit. For every even $J\ge2$ there are therefore two jump structures, and for $J=0$ and every odd~$J$ there is one. We search over $J\le9$, which gives $14$ jump structures, and train one candidate for each. Table~\ref{tab:pin-settings} lists the experimental settings.
The lengths are in units of~$L_{\mathrm{fit}}$, velocities in units of $\omega L_{\mathrm{fit}}$ and forces in units of $kL_{\mathrm{fit}}$, where $\omega=\sqrt{k/m}$.
The tolerance $\delta_{\mathrm{tol}}=10^{-2}$ corresponds to $0.2$~mm, $0.04$~m/s and $0.4$~N. We report the largest error $e_\tau$ of the jump times and the relative $L^2$ errors $e_y$ and $e_v$ of the deflection and of the velocity on $[0,T]$.

\begin{table}[!htb]
\centering\small
\caption{ {Settings of the robotic disassembly experiments.}}%
\label{tab:pin-settings}
\begin{tabular}{@{}ll@{}}
\toprule
System & $m=50$~g, $k=2000$~N/m, $c_{\mathrm d}=2$~N\,s/m, $N=40$~N, $L_{\mathrm{fit}}=19.5$~mm, $\mu^\star=(0.45,0.30)$, $T=1.48$~s \\
Optimizer & same as in Table~\ref{tab:settings}, with the time in units of $10$~ms; \\
          & then L-BFGS for at most $12{,}000$ iterations with the jump times fixed and the time in units of $0.1$~s \\
Initialization & $\mu=(0.5,0.35)$, the center of $\mathcal M$; jump times from the segmentation of the data \\
Structure search & $J_{\max}=9$ and $14$ jump structures \\
Acceptance test & $\delta_{\mathrm{tol}}=10^{-2}$, $\kappa=1.5$, $r_{\min}=L_{\mathrm{fit}}/1000$ \\
\bottomrule
\end{tabular}
\end{table}

\subsubsection{Forward Problem}
\label{sec:exp-pin-forward}

In the forward problem (Problem~\ref{prob:forward}), the friction coefficients $\mu=\mu^\star$ are known, the hook height $U(t)$ is the one recorded in the simulated pull, and no data are used ($\lambda_1=0$). The reference is the event-driven solution having $J^\star=8$ jumps and the mode sequence $\mathsf{SKSKSKSKR}$, with the breakaways at $0.594$, $0.868$, $1.136$ and $1.405$~s and the exit at $1.413$~s (Figure~\ref{fig:pin-reference} in Appendix~\ref{app:pin-forward}).

Training all networks together from equally spaced jump times fails. We therefore train the networks one flow interval at a time, in the order of the intervals, since the solution on a flow interval depends only on the intervals before it; this follows the sequential and causal training of PINNs for smooth problems~\citep{krishnapriyan2021characterizing,wang2024respecting}. Network~$j$ starts from the reset of the end state of network~$j-1$ and is trained on the flow equation, and the jump time $\tau_{j+1}$ is trained until the triggering guard vanishes, with the earlier networks and jump times fixed. After the last interval, all networks are trained together with the jump times fixed, as in the last stage of the optimizer (Table~\ref{tab:pin-settings}). Appendix~\ref{app:pin-forward} gives the results of this training and of the variants that fail.

\begin{figure}[!htb]
\centering
\includegraphics{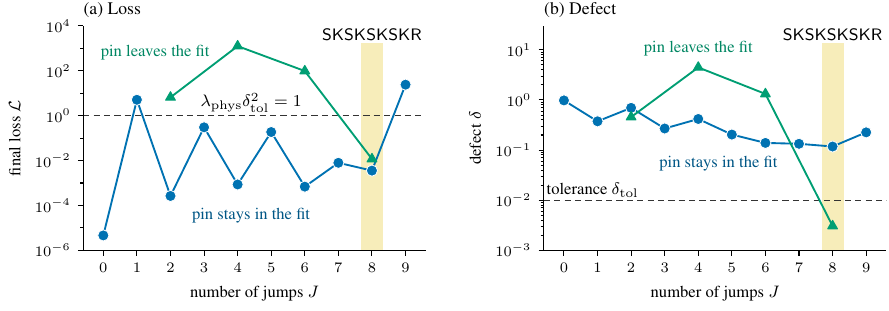}
\caption{ {Forward problem of the pin. (a) Final loss and (b) defect $\delta$ of the candidate of each jump structure, against its number of jumps $J$. Dashed lines are $\lambda_{\mathrm{phys}}\delta_{\mathrm{tol}}^2=1$ in (a) and the tolerance $\delta_{\mathrm{tol}}$ in (b). Only the candidate with $J=8$ whose last slip ends in the exit is below the tolerance (shaded).}}
\label{fig:pin-forward}
\end{figure}

Figure~\ref{fig:pin-forward} and Table~\ref{tab:pin-forward} show the final loss and the defect of the candidates.
Only the candidate with the mode sequence $\mathsf{SKSKSKSKR}$ has a defect below the tolerance, $\delta=3.1\times10^{-3}$, and Algorithm~\ref{alg:structure} returns it.

\begin{table}[!htb]
\centering\small
\caption{ {Forward problem of the pin: final loss and defect components of the trained candidate of each jump structure. }}
\label{tab:pin-forward}
\setlength{\tabcolsep}{4pt}
 {\input{tables/table_pin_forward}}
\end{table}

\FloatBarrier
\subsubsection{Inverse Problem}
\label{sec:exp-pin-inverse}

We now solve the inverse problem (Problem~\ref{prob:inverse}): from noisy measurements of the deflection of the spring, find how often the pin sticks and slips, whether its last slip ends in an arrest or in the exit, the jump times, the two friction coefficients and the velocity of the pin.

The data come from the MuJoCo simulator. The deflection is sampled at $1$~kHz ($K=1481$), with Gaussian noise of standard deviation $\varsigma=25~\mu$m (Appendix~\ref{app:pin-model}). In MuJoCo, the stuck pin creeps by about $20~\mu$m in each stick, and the friction switches to its kinetic value only $1.75$~ms after the pulling force exceeds $\mu_s^\star N+mg$. The pin therefore breaks away at the force that corresponds to $\mu_s=0.4515$. All errors in this section are measured against $\mu^\star$ and against the mode switches logged by MuJoCo, which have the mode sequence $\mathsf{SKSKSKSKR}$.

\begin{figure}[!htb]
\centering
\includegraphics{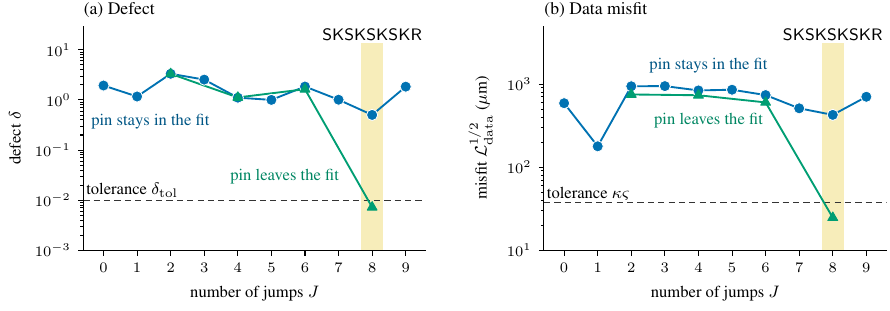}
\caption{ {Structure search in the inverse problem of the pin (first noise realization). (a) Defect $\delta$ and (b) data misfit $\mathcal{L}_{\mathrm{data}}^{1/2}$ of the candidate of each jump structure, against its number of jumps $J$. Dashed lines show the tolerances $\delta_{\mathrm{tol}}$ and $\kappa\varsigma=37.5~\mu$m. Only the candidate with $J=8$ whose last slip ends in the exit is below both tolerances (shaded).}}
\label{fig:pin-search}
\end{figure}

Figure~\ref{fig:pin-search} shows the defect and the data misfit of the candidates for the first noise realization (Table~\ref{tab:pin-candidates} in Appendix~\ref{app:pin-inverse}).
Only the candidate with the mode sequence $\mathsf{SKSKSKSKR}$ passes both tests, with $\delta=7.2\times10^{-3}$ and a misfit of $24.7~\mu$m, and Algorithm~\ref{alg:structure} returns it.

\begin{figure}[!htb]
\centering
\includegraphics{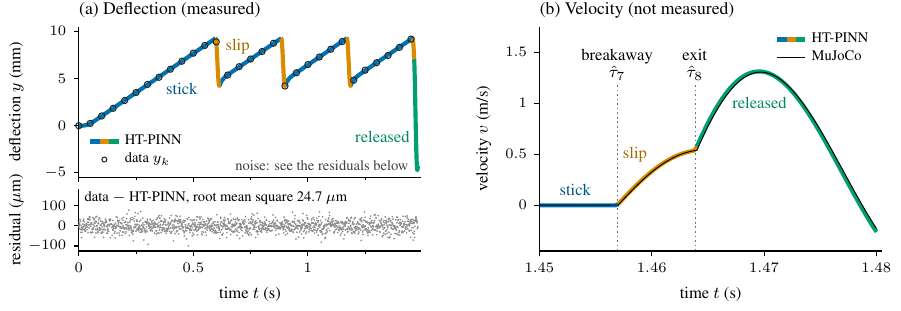}
\caption{ {Candidate returned by Algorithm~\ref{alg:structure} in the inverse problem of the pin ($J=8$). The color of the HT-PINN shows the mode of each flow interval. (a) Measured deflection of the spring and HT-PINN. (b) Velocity of the pin during the last slip and after the exit, with the identified times $\hat\tau_7$ of the last breakaway and $\hat\tau_8$ of the exit.}}
\label{fig:pin-trajectory}
\end{figure}

Figure~\ref{fig:pin-trajectory} shows the returned candidate. Its deflection follows the data through the four slips. The velocity of the pin, which is not measured, follows the simulation through the last slip, the exit and the oscillation of the released pin.

Table~\ref{tab:pin} lists the five noise realizations. Algorithm~\ref{alg:structure} returns the jump structure of the simulation in all of them, and none of the $61$ candidates of the other jump structures is accepted: their defect is at least $0.50$ (the candidate with $J=9$ is trained only in the first realization). The kinetic friction coefficient is identified within $0.07\%$ of the value set in MuJoCo.

\begin{table}[!htb]
\centering\small
\caption{ {Inverse problem of the pin with five noise realizations, showing the candidate returned by Algorithm~\ref{alg:structure}, with $e_{\mu_s}=|\hat\mu_s-\mu_s^\star|/\mu_s^\star$ and $e_{\mu_k}=|\hat\mu_k-\mu_k^\star|/\mu_k^\star$.}}
\label{tab:pin}
\setlength{\tabcolsep}{4pt}
\input{tables/table_pin_main}
\end{table}

\subsubsection{Parametric Surrogate}
\label{sec:exp-pin-surrogate}

\begin{figure}[!htb]
\centering
\includegraphics{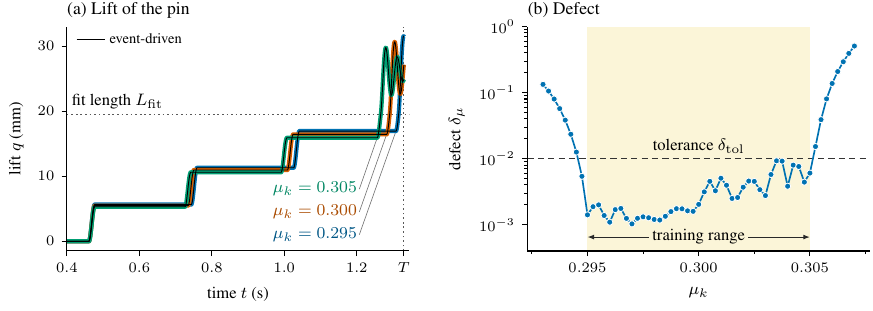}
\caption{ {Parametric surrogate of the pin for $\mu_k\in\mathcal{M}'=[0.295,0.305]$. (a) Lift of the pin for three values of $\mu_k$: surrogate (wide colored lines) and event-driven solution (thin black lines). The pin leaves the fit when its lift reaches $L_{\mathrm{fit}}$. (b) Defect $\delta_\mu$ of the surrogate at $57$ test values of~$\mu_k$. The band marks the training range $\mathcal{M}'$, and the dashed line is the tolerance $\delta_{\mathrm{tol}}$. }}%
\label{fig:pin-surrogate}
\end{figure}

We build a surrogate that gives the solution of~\eqref{eq:pin} for all kinetic friction coefficients $\mu_k\in\mathcal{M}'=[0.295,0.305]$ at once (Problem~\ref{prob:surrogate}), with $\mu_s=\mu_s^\star$. The hook follows the trajectory $U(t)=(20~\mathrm{mm/s})\,t$ and not the measured height, which contains the robot's reaction to the slips of the simulated pull. The slips occur at other times when $\mu_k$ changes. The horizon $T=1.33$~s ends shortly after the pin has left the fit for every $\mu_k\in\mathcal{M}'$. At all test values of~$\mu_k$, the event-driven solution has the mode sequence $\mathsf{SKSKSKSKR}$, but its jump times depend strongly on~$\mu_k$. The first breakaway, at $0.461$~s, does not depend on~$\mu_k$. For larger~$\mu_k$, however, each slip lifts the pin less, so the hook needs less time to stretch the spring back to the breakaway force. From $\mu_k=0.295$ to $0.305$, each slip moves the later breakaways earlier and the last breakaway, after three slips, moves from $1.308$~s to $1.256$~s as in Figure~\ref{fig:pin-surrogate}(a).

We fix the jump structure that Algorithm~\ref{alg:structure} returns in the forward problem (Section~\ref{sec:exp-pin-forward}), with $J=8$ jumps, and use one network for each of the nine flow intervals. Each network takes the normalized time on its flow interval and $\mu_k$ as inputs (Figure~\ref{fig:surrogate} in Appendix~\ref{app:pin-surrogate}). Instead of the single network~$a_\vartheta$ of Section~\ref{sec:parametric}, a small network for each jump gives, as a function of~$\mu_k$, the length of the flow interval that ends at this jump. The jump time $\tau_j(\mu_k)$ then depends only on the first $j$ of these networks, so the networks can be trained one flow interval at a time, as in the forward problem. The surrogate has $77{,}978$ parameters. It is trained without data (Appendix~\ref{app:pin-surrogate}): first one flow interval at a time, with the loss averaged over $11$ equally spaced values of $\mu_k$ in~$\mathcal{M}'$, and then all networks together, with the jump times fixed, on $21$ values. We test it against the event-driven solution at $57$ equally spaced values of $\mu_k$ in $[0.293,0.307]$, $41$ in~$\mathcal{M}'$ and $16$ outside it.

Figure~\ref{fig:pin-surrogate}(a) shows the lift of the pin for three values of~$\mu_k$. The surrogate follows the event-driven solution through all four slips, which lift the pin less and come earlier for larger~$\mu_k$. At the $41$ test values in~$\mathcal{M}'$, $e_\tau\le0.30$~ms, $e_y\le0.42\%$ and $e_v\le3.4\%$, and the defect $\delta_\mu$ lies between $1.0\times10^{-3}$ and $9.3\times10^{-3}$, below the tolerance (Figure~\ref{fig:pin-surrogate}(b)). Outside~$\mathcal{M}'$, the defect and the errors grow quickly: the defect exceeds the tolerance at $15$ of the $16$ test values, and $e_\tau$ reaches $14$~ms at $\mu_k=0.307$, only $0.002$ beyond~$\mathcal{M}'$. The defect, which needs no reference solution, therefore shows for which $\mu_k$ the surrogate can be used. On one core of an Apple~M2, the trained surrogate gives the eight jump times for one value of~$\mu_k$ in $0.07$~ms and for $1000$ values at once in $0.6$~ms, and the trajectory at $2001$ times in $5$~ms, whereas one MuJoCo simulation of the pull takes $39$~ms. Training the surrogate takes $30$~min.

%% file: tables/table_forward_sweep.tex
\begin{tabular}{@{}crrrrrrrr@{}}
\toprule
$J$ & $\mathcal{L}$ & $\delta_{\mathrm{init}}$ & $\delta_{\mathrm{flow}}$ & $\delta_{\mathrm{jump}}$ & $\delta_{\mathrm{guard}}$ & $\delta_C$ & $\delta_D$ & $\delta$ \\
\midrule
0 & $7.8{\times}10^{-4}$ & $4.6{\times}10^{-7}$ & $5.2{\times}10^{-4}$ & -- & -- & $19$ & -- & $19$ \\
1 & $2.6{\times}10^{-4}$ & $8.3{\times}10^{-7}$ & $2.5{\times}10^{-4}$ & $2.6{\times}10^{-6}$ & $8.5{\times}10^{-7}$ & $6.3$ & $0$ & $6.3$ \\
2 & $8.9{\times}10^{-3}$ & $2.7{\times}10^{-6}$ & $1.4{\times}10^{-3}$ & $1.2{\times}10^{-5}$ & $1.8{\times}10^{-6}$ & $1.0$ & $0$ & $1.0$ \\
3 & $1.2{\times}10^{-2}$ & $5.3{\times}10^{-5}$ & $1.5{\times}10^{-3}$ & $3.5{\times}10^{-5}$ & $1.8{\times}10^{-5}$ & $4.0{\times}10^{-5}$ & $0$ & $1.5{\times}10^{-3}$ \\
4 & $46$ & $2.1{\times}10^{-2}$ & $0.11$ & $2.5{\times}10^{-2}$ & $1.1{\times}10^{-2}$ & $2.5{\times}10^{-2}$ & $0$ & $0.11$ \\
5 & $4.4$ & $1.7{\times}10^{-3}$ & $1.7{\times}10^{-2}$ & $7.8{\times}10^{-3}$ & $1.2{\times}10^{-2}$ & $1.6{\times}10^{-2}$ & $2.2$ & $2.2$ \\
6 & $18$ & $1.0{\times}10^{-2}$ & $6.4{\times}10^{-2}$ & $1.4{\times}10^{-2}$ & $2.0{\times}10^{-2}$ & $0.23$ & $2.3$ & $2.3$ \\
\bottomrule
\end{tabular}

%% file: tables/table_inverse_main.tex
\begin{tabular}{@{}lcccccccc@{}}
\toprule
realization & $\hat J$ & $\hat\mu$ & $e_\mu$ & $e_\mu$, least squares & $e_\tau$ & $e_\xi$ & $\delta$ & misfit \\
 & & & ($10^{-3}$) & ($10^{-3}$) & (ms) & ($10^{-2}$) & ($10^{-3}$) & (cm) \\
\midrule
1 & 3 & $0.8015$ & $1.51$ & $1.71$ & $3.6$ & $4.9$ & $1.4$ & $5.60$ \\
2 & 3 & $0.7956$ & $4.44$ & $4.30$ & $10.6$ & $14.3$ & $1.9$ & $3.63$ \\
3 & 3 & $0.7993$ & $0.67$ & $0.74$ & $1.4$ & $2.0$ & $2.6$ & $5.33$ \\
4 & 3 & $0.7960$ & $4.03$ & $3.51$ & $9.5$ & $13.0$ & $2.7$ & $5.05$ \\
5 & 3 & $0.8010$ & $1.04$ & $0.63$ & $2.3$ & $3.3$ & $1.4$ & $4.50$ \\
\midrule
mean $\pm$ std & 3 & $0.7987\pm0.0028$ & $2.34\pm1.76$ & $2.18\pm1.66$ & $5.5\pm4.2$ & $7.5\pm5.7$ & $2.0\pm0.6$ & $4.82\pm0.78$ \\
\bottomrule
\end{tabular}

%% file: tables/table_baselines_main.tex
\begin{tabular}{@{}lrcccc@{}}
\toprule
Method & Parameters & $e_\mu$ & Impact-time error (s) & Rel.\ error of $q$ & Rel.\ error of $v$ \\
\midrule
Data-only network & 8\,513 & -- & $3.1\times10^{-2}$ (10 minima) & $1.4\times10^{0}$ & $1.4\times10^{1}$ \\
Compliant-contact PINN, $k=10^{4}$~s$^{-2}$ & 8\,579 & $3.0\times10^{-1}$ & no impact & $2.7\times10^{-1}$ & $2.5\times10^{0}$ \\
\midrule
HT-PINN (ours) & 4\,749 & $1.5\times10^{-3}$ & $3.6\times10^{-3}$ & $7.5\times10^{-3}$ & $1.4\times10^{-1}$ \\
\bottomrule
\end{tabular}

%% file: tables/table_pin_forward.tex
\begin{tabular}{@{}clrrrrrrrr@{}}
\toprule
$J$ & modes & $\mathcal{L}$ & $\delta_{\mathrm{init}}$ & $\delta_{\mathrm{flow}}$ & $\delta_{\mathrm{jump}}$ & $\delta_{\mathrm{guard}}$ & $\delta_C$ & $\delta_D$ & $\delta$ \\
\midrule
0 & $\mathsf{S}$ & $4.6{\times}10^{-6}$ & $8.5{\times}10^{-9}$ & $2.8{\times}10^{-4}$ & -- & -- & $0.98$ & -- & $0.98$ \\
1 & $\mathsf{SK}$ & $5.10$ & $1.8{\times}10^{-4}$ & $0.37$ & $2.0{\times}10^{-4}$ & $5.1{\times}10^{-5}$ & $0.11$ & $0$ & $0.37$ \\
2 & $\mathsf{SKS}$ & $2.6{\times}10^{-4}$ & $4.0{\times}10^{-8}$ & $2.9{\times}10^{-4}$ & $6.2{\times}10^{-7}$ & $9.6{\times}10^{-7}$ & $0.70$ & $0$ & $0.70$ \\
2 & $\mathsf{SKR}$ & $6.55$ & $1.7{\times}10^{-4}$ & $0.45$ & $2.1{\times}10^{-3}$ & $3.0{\times}10^{-4}$ & $3.0{\times}10^{-4}$ & $0$ & $0.45$ \\
3 & $\mathsf{SKSK}$ & $0.30$ & $6.4{\times}10^{-5}$ & $0.27$ & $1.1{\times}10^{-4}$ & $3.7{\times}10^{-5}$ & $0.12$ & $0$ & $0.27$ \\
4 & $\mathsf{SKSKS}$ & $8.6{\times}10^{-4}$ & $6.4{\times}10^{-7}$ & $1.1{\times}10^{-3}$ & $5.8{\times}10^{-6}$ & $3.6{\times}10^{-6}$ & $0.42$ & $0$ & $0.42$ \\
4 & $\mathsf{SKSKR}$ & $1.3{\times}10^{3}$ & $8.2{\times}10^{-4}$ & $1.30$ & $0.18$ & $0.26$ & $0.22$ & $4.46$ & $4.46$ \\
5 & $\mathsf{SKSKSK}$ & $0.19$ & $4.3{\times}10^{-5}$ & $0.20$ & $1.1{\times}10^{-4}$ & $1.0{\times}10^{-4}$ & $0.11$ & $0$ & $0.20$ \\
6 & $\mathsf{SKSKSKS}$ & $6.9{\times}10^{-4}$ & $1.4{\times}10^{-6}$ & $1.2{\times}10^{-3}$ & $1.9{\times}10^{-6}$ & $2.0{\times}10^{-6}$ & $0.14$ & $0$ & $0.14$ \\
6 & $\mathsf{SKSKSKR}$ & $98$ & $2.4{\times}10^{-5}$ & $0.59$ & $4.2{\times}10^{-2}$ & $5.8{\times}10^{-2}$ & $6.6{\times}10^{-2}$ & $1.32$ & $1.32$ \\
7 & $\mathsf{SKSKSKSK}$ & $7.9{\times}10^{-3}$ & $4.3{\times}10^{-6}$ & $2.9{\times}10^{-3}$ & $8.4{\times}10^{-6}$ & $7.1{\times}10^{-6}$ & $0.13$ & $0$ & $0.13$ \\
8 & $\mathsf{SKSKSKSKS}$ & $3.6{\times}10^{-3}$ & $1.1{\times}10^{-6}$ & $1.3{\times}10^{-3}$ & $7.6{\times}10^{-6}$ & $7.8{\times}10^{-6}$ & $0.12$ & $0$ & $0.12$ \\
8 & $\mathsf{SKSKSKSKR}$ & $1.2{\times}10^{-2}$ & $5.5{\times}10^{-6}$ & $3.1{\times}10^{-3}$ & $2.1{\times}10^{-5}$ & $1.7{\times}10^{-5}$ & $9.0{\times}10^{-6}$ & $0$ & $3.1{\times}10^{-3}$ \\
9 & $\mathsf{SKSKSKSKSK}$ & $24$ & $2.5{\times}10^{-5}$ & $0.23$ & $1.8{\times}10^{-2}$ & $1.7{\times}10^{-2}$ & $7.5{\times}10^{-2}$ & $0$ & $0.23$ \\
\bottomrule
\end{tabular}

%% file: tables/table_pin_main.tex
\begin{tabular}{@{}lcccccccccc@{}}
\toprule
realization & $\hat J$ & $\hat\mu_s$ & $\hat\mu_k$ & $e_{\mu_s}$ & $e_{\mu_k}$ & $e_\tau$ & $e_y$ & $e_v$ & $\delta$ & misfit \\
 & & & & (\%) & (\%) & (ms) & (\%) & (\%) & ($10^{-3}$) & ($\mu$m) \\
\midrule
1 & 8 & $0.45144$ & $0.30002$ & $0.32$ & $0.007$ & $0.41$ & $0.07$ & $3.0$ & $7.2$ & $24.7$ \\
2 & 8 & $0.45147$ & $0.30002$ & $0.33$ & $0.008$ & $0.40$ & $0.07$ & $3.7$ & $8.4$ & $25.1$ \\
3 & 8 & $0.45153$ & $0.30007$ & $0.34$ & $0.024$ & $0.43$ & $0.06$ & $3.1$ & $7.2$ & $25.3$ \\
4 & 8 & $0.45143$ & $0.30020$ & $0.32$ & $0.068$ & $0.39$ & $0.06$ & $3.0$ & $7.2$ & $24.5$ \\
5 & 8 & $0.45147$ & $0.29998$ & $0.33$ & $0.007$ & $0.43$ & $0.07$ & $2.8$ & $6.3$ & $25.3$ \\
\midrule
mean & 8 & $0.45147$ & $0.30006$ & $0.33$ & $0.023$ & $0.41$ & $0.06$ & $3.1$ & $7.2$ & $25.0$ \\
std & & $0.00004$ & $0.00009$ & $0.01$ & $0.026$ & $0.02$ & $0.01$ & $0.3$ & $0.7$ & $0.4$ \\
\bottomrule
\end{tabular}

%% file: sections/06_conclusion.tex
\FloatBarrier
\section{Conclusion}
\label{sec:conclusion}

We have presented a physics-informed neural network for
inversion and surrogate modeling of hybrid dynamical systems. It builds
the hybrid time domain into the architecture, with one network per flow
interval and trainable jump times, and selects the number of jumps and the
triggering guards by an acceptance test on the data misfit and the defect.
We proved that zero defect characterizes solutions, that a sufficiently
small defect implies the correct jump structure and bounds the errors of
the jump times and the trajectory, and that, for identifiable parameters
and noise-free data, a vanishing defect and data misfit imply convergence
to the true parameters. Detailed numerical experiments were shown on
two different hybrid systems, a bouncing ball and the extraction of a press-fitted pin in
robotic disassembly.
The study has a limitation that the number of jump structures can grow
exponentially with the number of jumps and this increases the complexity
of our method exponentially.

%% file: sections/07_statements.tex
\section*{Acknowledgments}\nobreak
This material is based upon work supported in part by award NSF-CMMI-2618914.

\section*{Code availability}\nobreak
Supporting code is available at \url{https://github.com/shivanshutripath/HT-PINNs}.

%% file: sections/appendix.tex
\section{Proofs}\label{app:proofs}

We state the following facts that we use in our proofs.

\begin{fact}\label{fact:lip}
Locally Lipschitz map is Lipschitz on every compact set.
\end{fact}

\begin{fact}[Gr\"onwall estimate]\label{fact:gronwall}
Let $f$ be $L_f$-Lipschitz on a set $\mathcal{K}\subset\mathbb{R}^{n_\xi}$,
i.e., $\lVert f(x)-f(y)\rVert_2\le L_f\lVert x-y\rVert_2$ for all $x,y\in\mathcal{K}$.
Let $\psi\colon[a,b]\to\mathcal{K}$ be a solution of $\dot\psi=f(\psi)$, and
let $\hat\xi\colon[a,b]\to\mathcal{K}$ be continuously differentiable, with
residual $r(s)=\dot{\hat\xi}(s)-f(\hat\xi(s))$.
Then, for all $t\in[a,b]$,
\begin{equation}\label{eq:gronwall}
\big\lVert \hat\xi(t)-\psi(t)\big\rVert_2
\le e^{L_f(t-a)}\Big(\big\lVert \hat\xi(a)-\psi(a)\big\rVert_2
+\int_a^t\lVert r(s)\rVert_2\,\mathrm{d}s\Big).
\end{equation}
\end{fact}

\begin{proof}
Estimates of this type are classical \citep[Section~I.10]{hairer1993solving}
and have been used for a~posteriori error estimation of PINNs
\citep[Theorem~III.1]{hillebrecht2022certified}.
Fix $t\in[a,b]$, let $w(s)=\lVert \hat\xi(s)-\psi(s)\rVert_2$ for $s\in[a,t]$, and let
$E_t=w(a)+\int_a^t\lVert r(\tau)\rVert_2\,\mathrm{d}\tau$, so that \eqref{eq:gronwall}
gives $w(t)\le E_t\,e^{L_f(t-a)}$.
Since $\dot\psi=f(\psi)$, we have
$\dot{\hat\xi}-\dot\psi=r+f(\hat\xi)-f(\psi)$, and
$\lVert f(\hat\xi)-f(\psi)\rVert_2\le L_f\,w$ because $\hat\xi$ and $\psi$ take values
in~$\mathcal{K}$. Integrating over $[a,s]$ and taking norms gives, for all
$s\in[a,t]$,
\begin{align*}
w(s)&\le w(a)+\int_a^s\lVert r(\tau)\rVert_2\,\mathrm{d}\tau
      +L_f\int_a^s w(\tau)\,\mathrm{d}\tau\\
    &\le E_t+L_f\int_a^s w(\tau)\,\mathrm{d}\tau,
\end{align*}
where the second step uses $s\le t$. Since $E_t$ does not depend on~$s$,
Gr\"onwall's inequality \citep[Appendix~A]{khalil2002nonlinear} gives
$w(s)\le E_t\,e^{L_f(s-a)}$ on $[a,t]$; taking $s=t$ proves
\eqref{eq:gronwall}.
\end{proof}

For a mode $\sigma$, a guard $i\in I(\sigma)$ and a parameter $\mu$, let
\begin{equation}\label{eq:m}
m_{\sigma,i}(\xi,\mu)=\max\big\{\gamma_{\sigma,i}(\xi,\mu),\
\dot\gamma_{\sigma,i}(\xi,\mu)\big\}.
\end{equation}
By \eqref{eq:active} and \eqref{eq:CD}, guard $i$ is active at $\xi$ if
and only if $m_{\sigma,i}(\xi,\mu)\le 0$, and $(\xi,\sigma)\in D_\mu$ if
and only if $m_{\sigma,i}(\xi,\mu)\le 0$ for some $i\in I(\sigma)$.

\subsection{Proof of Proposition~\ref{prop:zero}}\label{app:prop1}

Consider $\tau_0=0$ and $\tau_{J+1}=T$.

(a) Let $\delta_\mu(\hat\phi)=0$. Since every term of $\delta_\mu$ is
nonnegative, each of them vanishes.  Let $j\in\{0,\dots,J\}$ with $\tau_j<\tau_{j+1}$. Since $\hat\xi(\cdot,j)$ is
continuously differentiable, the residual $e(\cdot,j)$ is continuous, so
$\delta_{\mathrm{flow}}=0$ forces $e(\cdot,j)$ to vanish on all of
$[\tau_j,\tau_{j+1}]$, i.e.,
\[
\partial_t\hat\xi(t,j)=f_{\sigma_j}\big(\hat\xi(t,j),\mu\big)
\quad\text{for all } t\in[\tau_j,\tau_{j+1}].
\]
As the mode $\sigma_j$ is constant on this interval,
$\dot{\hat\phi}(t,j)\in F(\hat\phi(t,j),\mu)$. Likewise, $\delta_C=0$ means
that all guards of mode $\sigma_j$ are nonnegative, so
$\hat\phi(t,j)\in C_\mu$ for all $t\in[\tau_j,\tau_{j+1}]$. Hence
\eqref{eq:flow} holds.

Let $j\in\{1,\dots,J\}$. Since
$\delta_{\mathrm{guard}}=\delta_D=0$,
$
\gamma_{\sigma_{j-1},i_j}(\hat\xi_j^-,\mu)=0
\text{~and~}
\dot\gamma_{\sigma_{j-1},i_j}(\hat\xi_j^-,\mu)\le 0,
$
so $i_j\in A_{\sigma_{j-1}}(\hat\xi_j^-,\mu)$ and
$\hat\phi(\tau_j,j-1)\in D_\mu$. Since $\delta_{\mathrm{jump}}=0$ and
$\sigma_j=\nu(\sigma_{j-1},i_j)$,
\begin{align*}
\hat\phi(\tau_j,j)
&=\big(R_{\sigma_{j-1},i_j}(\hat\xi_j^-,\mu),\,\nu(\sigma_{j-1},i_j)\big)\in G\big(\hat\phi(\tau_j,j-1),\mu\big),
\end{align*}
where the inclusion uses $i_j\in A_{\sigma_{j-1}}(\hat\xi_j^-,\mu)$. Hence
\eqref{eq:jump} holds, and jump~$j$ is triggered by guard~$i_j$.

With $\delta_{\mathrm{init}}=0$ gives
$\hat\phi(0,0)=(\xi_0,\sigma_0^\star)$.
Therefore, $\hat\phi$ is a solution with initial state
$(\xi_0,\sigma_0^\star)$ in which each jump~$j$ is triggered by
guard~$i_j$.

(b) Let $\phi=(\xi,\sigma)$ be a solution with initial state
$(\xi_0,\sigma_0^\star)$ and jump times $0<\tau_1<\cdots<\tau_J<T$. Write
$\xi_j^-=\xi(\tau_j,j-1)$ for the state just before jump~$j$, and let $i_j$
be a guard that triggers jump~$j$. We first show that $\phi$ is a candidate
with structure $(J;\,i_1,\dots,i_J)$ and then that every term of
$\delta_\mu(\phi)$ vanishes.

The intervals $[\tau_j,\tau_{j+1}]$ all have positive
length. On each of them, \eqref{eq:flow} gives
$\dot\xi(t,j)=f_{\sigma_j}(\xi(t,j),\mu)$ for almost all~$t$. Since
$\xi(\cdot,j)$ is absolutely continuous and the right-hand side is
continuous in~$t$, $\xi(\cdot,j)$ is continuously differentiable and the
equation holds for every $t\in[\tau_j,\tau_{j+1}]$. By \eqref{eq:reset},
$\sigma_j=\nu(\sigma_{j-1},i_j)$ and
$\xi(\tau_j,j)=R_{\sigma_{j-1},i_j}(\xi_j^-,\mu)$ for $j=1,\dots,J$. Hence
$\phi$ is a candidate with structure $(J;\,i_1,\dots,i_J)$.

The flow equation holds on every closed interval, so
$\delta_{\mathrm{flow}}=0$. By \eqref{eq:flow}, $\phi(t,j)\in C_\mu$ in the
interior of each interval, hence on all of $[\tau_j,\tau_{j+1}]$ because
$C_\mu$ is closed; thus $\delta_C=0$.

The reset identity above gives $\delta_{\mathrm{jump}}=0$.
Since $i_j$ is active at $\xi_j^-$, we have $\delta_D=0$ and
$\gamma_{\sigma_{j-1},i_j}(\xi_j^-,\mu)\le 0$. The reverse inequality holds
because $(\xi_j^-,\sigma_{j-1})=\phi(\tau_j,j-1)\in C_\mu$. Hence this guard
vanishes at $\xi_j^-$, and $\delta_{\mathrm{guard}}=0$.
Since $\phi(0,0)=(\xi_0,\sigma_0^\star)$,
$\delta_{\mathrm{init}}=0$. Hence $\delta_\mu(\phi)=0$.\hfill$\square$

\subsection{Proof of Theorem~\ref{thm:main}}\label{app:thm1}

Each
$\xi^\star(\cdot,j)$ extends to a solution $\psi_j$ of
$\dot\psi=f_{\sigma_j^\star}(\psi)$ on an open interval containing
$[\tau_j^\star,\tau_{j+1}^\star]$, as $f_{\sigma_j^\star}$ is locally
Lipschitz. For $j<J^\star$, let
$g_j(t)=\gamma_{\sigma_j^\star,i_{j+1}^\star}(\psi_j(t))$. Then
$g_j(\tau_{j+1}^\star)=0$ by~\eqref{eq:guardzero}, and
$\dot g_j=\dot\gamma_{\sigma_j^\star,i_{j+1}^\star}(\psi_j)$. By
Definition~\ref{def:regular} and the remark after~\eqref{eq:m},
$\dot g_j(\tau_{j+1}^\star)<0$, and $m_{\sigma_j^\star,i}(\psi_j(t))>0$ for
all $i\in I(\sigma_j^\star)$ and $t\in[\tau_j^\star,\tau_{j+1}^\star]$,
unless $j<J^\star$, $i=i_{j+1}^\star$ and $t=\tau_{j+1}^\star$. By
continuity and compactness, there are $\eta>0$, with
$3\eta\le\min_j(\tau_{j+1}^\star-\tau_j^\star)$, and then
$\rho,\beta>0$ such that every $\psi_j$ is defined on
$\mathcal{T}_j=[\tau_j^\star-\eta,\tau_{j+1}^\star+\eta]$,
$\dot g_j(t)\le-\beta$ for $|t-\tau_{j+1}^\star|\le\eta$, and
$m_{\sigma_j^\star,i}(\psi_j(t))\ge\rho$ for all~$i$ and
$t\in\mathcal{T}_j$ with $t\le T$, unless $j<J^\star$, $i=i_{j+1}^\star$
and $t>\tau_{j+1}^\star-\eta$. Hence
$|g_j(t)|\ge\beta\,|t-\tau_{j+1}^\star|$ for
$|t-\tau_{j+1}^\star|\le\eta$, and
$g_j(\tau_{j+1}^\star+\eta)\le-\beta\eta$.

By Assumption~\ref{ass:regularity} and Fact~\ref{fact:lip}, there are
$L_f$, $L_R$, $L_\gamma$ and $M_f$ such that, on each compact set
$\mathcal{K}_j$ of points within distance~$1$ of $\psi_j(\mathcal{T}_j)$,
the map $f_{\sigma_j^\star}$ is $L_f$-Lipschitz with
$\lVert f_{\sigma_j^\star}\rVert_2\le M_f$, $R_{\sigma_j^\star,i_{j+1}^\star}$ is
$L_R$-Lipschitz if $j<J^\star$, and $\gamma_{\sigma_j^\star,i}$,
$\dot\gamma_{\sigma_j^\star,i}$ and hence $m_{\sigma_j^\star,i}$ are
$L_\gamma$-Lipschitz. In particular, $\lVert \dot\psi_j\rVert_2\le M_f$
on~$\mathcal{T}_j$. Let
$\Delta=\max_j(\tau_{j+1}^\star-\tau_j^\star)+2\eta$, $a_0=0$, $b_0=1$ and
\begin{gather}
d_j=e^{L_f\Delta}(b_j+1), \qquad
a_{j+1}=\frac{1+L_\gamma d_j}{\beta}, \qquad
b_{j+1}=1+L_R\,d_j+(1+L_R)\,M_f\,a_{j+1},\label{eq:recursion}\\
c=\max_{0\le j\le J^\star}\max\{a_j,d_j\}, \qquad
\bar\delta=\frac{1}{2}\min\Big\{\frac{1}{d_{\max}},\
\frac{\min\{\rho,\,\beta\eta\}}{1+L_\gamma d_{\max}}\Big\},\label{eq:constants}
\end{gather}
where $d_{\max}=\max_{j\le J^\star}d_j$. Then $\bar\delta>0$ and
$c\ge d_0\ge2$. Every $\delta\le\bar\delta$ satisfies $d_j\delta<1$ and
$(1+L_\gamma d_j)\delta<\rho$ for $0\le j\le J^\star$, and also
$a_j\delta<\eta$, since $a_0=0$ and $\beta a_j=1+L_\gamma d_{j-1}$ for $j\ge1$.

Let $\hat\phi$ be a candidate with structure $(J;\,i_1,\dots,i_J)$ and
defect $\delta\le\bar\delta$. We show by induction on $j=0,\dots,J^\star$
the following claim: $\hat\phi$ has at least $j$ jumps, $i_l=i_l^\star$
for $1\le l\le j$ and hence $\sigma_l=\sigma_l^\star$ for $l\le j$,
$|\tau_j-\tau_j^\star|\le a_j\delta$ and
$\lVert \hat\xi(\tau_j,j)-\psi_j(\tau_j)\rVert_2\le b_j\delta$. For $j=0$, it holds
because $\tau_0=\tau_0^\star$ and
$\lVert \hat\xi(0,0)-\psi_0(0)\rVert_2=\delta_{\mathrm{init}}\le\delta$. Assume the
claim for some~$j$. We first show that
\begin{equation}\label{eq:flowbound}
\big\lVert \hat\xi(t,j)-\psi_j(t)\big\rVert_2\le d_j\,\delta
\qquad\text{for } t\in[\tau_j,\tau_{j+1}],\ t\le\tau_{j+1}^\star+\eta.
\end{equation}
For such~$t$, $[\tau_j,t]\subset\mathcal{T}_j$, as $a_j\delta<\eta$. The
bound holds at $t=\tau_j$, as $b_j\le d_j$. As long as
$\lVert \hat\xi(t,j)-\psi_j(t)\rVert_2\le1$, both arcs lie in~$\mathcal{K}_j$, and
Fact~\ref{fact:gronwall} with $f=f_{\sigma_j}=f_{\sigma_j^\star}$ bounds
this distance by $e^{L_f\Delta}(b_j\delta+\delta_{\mathrm{flow}})\le
d_j\delta<1$. By continuity, the distance never reaches~$1$, which
proves~\eqref{eq:flowbound}.

If $j=J^\star$, then $\tau_{j+1}\le T=\tau_{j+1}^\star$. If $j<J^\star$,
suppose that $\tau_{j+1}\ge\tau_{j+1}^\star+\eta$. At
$t=\tau_{j+1}^\star+\eta$, \eqref{eq:flowbound} and the definition of
$\delta_C$ for the mode $\sigma_j=\sigma_j^\star$ give
$g_j(t)\ge-(1+L_\gamma d_j)\delta=-\beta a_{j+1}\delta>-\beta\eta$, which
contradicts $g_j(\tau_{j+1}^\star+\eta)\le-\beta\eta$. Hence
$\tau_{j+1}<\tau_{j+1}^\star+\eta<\tau_{j+2}^\star\le T=\tau_{J+1}$, so
that the candidate has a $(j+1)$th jump. In both cases,
\eqref{eq:flowbound} holds on $[\tau_j,\tau_{j+1}]\subset\mathcal{T}_j$.
If the candidate has a $(j+1)$th jump, the definitions of
$\delta_{\mathrm{guard}}$ and $\delta_D$ give
$m_{\sigma_j^\star,i_{j+1}}(\hat\xi(\tau_{j+1},j))\le\delta$,
and~\eqref{eq:flowbound} gives
$m_{\sigma_j^\star,i_{j+1}}(\psi_j(\tau_{j+1}))\le(1+L_\gamma d_j)\delta<\rho$.
By the choice of~$\rho$, this is possible only if $j<J^\star$,
$i_{j+1}=i_{j+1}^\star$ and $\tau_{j+1}>\tau_{j+1}^\star-\eta$. In
particular, there is no $(J^\star+1)$th jump.

If $j<J^\star$, then $\tau_{j+1}$ and $\tau_{j+1}^\star$ lie in
$\mathcal{T}_j\cap\mathcal{T}_{j+1}$, as $|\tau_{j+1}-\tau_{j+1}^\star|<\eta$.
With $i_{j+1}=i_{j+1}^\star$, the definition of $\delta_{\mathrm{guard}}$
and~\eqref{eq:flowbound} give
$\beta|\tau_{j+1}-\tau_{j+1}^\star|\le|g_j(\tau_{j+1})|\le(1+L_\gamma d_j)\delta
=\beta a_{j+1}\delta$. By~\eqref{eq:reset},
$\psi_{j+1}(\tau_{j+1}^\star)
=R_{\sigma_j^\star,i_{j+1}^\star}(\psi_j(\tau_{j+1}^\star))$, and
$\lVert \hat\xi(\tau_{j+1},j)-\psi_j(\tau_{j+1}^\star)\rVert_2\le(d_j+M_fa_{j+1})\delta$
by~\eqref{eq:flowbound} and $\lVert \dot\psi_j\rVert_2\le M_f$. The definition of
$\delta_{\mathrm{jump}}$, the Lipschitz bound on this reset and
$\lVert \dot\psi_{j+1}\rVert_2\le M_f$ give
$\lVert \hat\xi(\tau_{j+1},j+1)-\psi_{j+1}(\tau_{j+1})\rVert_2
\le\delta+L_R(d_j+M_fa_{j+1})\delta+M_fa_{j+1}\delta=b_{j+1}\delta$, which
completes the induction. Thus $J=J^\star$ and $i_j=i_j^\star$ for all~$j$,
which is~(i). Part~(ii) follows from $a_j\le c$, and (iii) from
$d_j\le c$, as \eqref{eq:flowbound} holds on $[\tau_j,\tau_{j+1}]$ for
every~$j$ and $\psi_j=\xi^\star(\cdot,j)$ on
$[\tau_j^\star,\tau_{j+1}^\star]$.\hfill$\square$

\subsection{Proof of Corollary~\ref{cor:inverse}}
\label{app:cor1}

(a) By Assumption~\ref{ass:regularity} and Fact~\ref{fact:lip}, the maps
$f_\sigma$, $R_{\sigma,i}$, $\gamma_{\sigma,i}$ and $\dot\gamma_{\sigma,i}$
are Lipschitz on the compact set $\mathcal{X}\times\mathcal{M}$, with a
common constant $L_0>0$. Let $L_{\mathcal{M}}=TL_0$. For a
candidate with values in~$\mathcal{X}$, replacing $\mu$ by $\mu^\star$
changes the flow residual by at most $L_0\lVert \mu-\mu^\star\rVert_2$ at each time,
hence $\delta_{\mathrm{flow}}$ by $TL_0\lVert \mu-\mu^\star\rVert_2$.
Hence
$\delta_{\mu^\star}(\hat\phi)\le\delta_\mu(\hat\phi)
+L_{\mathcal{M}}\lVert \mu-\mu^\star\rVert_2=\varepsilon$, and (a) follows from
Theorem~\ref{thm:main}.

(b) Let $\delta_n=\delta_{\mu^n}(\hat\phi^n)$. If $\mu^n\to\mu^\star$, then
$\delta_n+L_{\mathcal{M}}\lVert \mu^n-\mu^\star\rVert_2\to0$, and (a) gives the other
assertions for all large~$n$. As $\mathcal{M}$ is compact, it suffices to
show that every convergent subsequence of $(\mu^n)$ has limit~$\mu^\star$.
Let a subsequence, not relabeled, converge to~$\bar\mu\in\mathcal{M}$.
Since the candidates have at most $J_{\max}$ jumps, we may pass to a
further subsequence along which the jump structure and the indices~$j_k$
of~\eqref{eq:dataflow} do not depend on~$n$, and $\tau_j^n\to\bar\tau_j$.
Integrating the flow residual over $[\tau_j^n,t]$ gives
\begin{equation}\label{eq:corflow}
\Big\lVert\hat\xi^n(t,j)-\hat\xi^n(\tau_j^n,j)-\int_{\tau_j^n}^{t}
f_{\sigma_j}\big(\hat\xi^n(s,j),\mu^n\big)\,\mathrm{d}s\Big\rVert_2\le\delta_n,
\qquad t\in[\tau_j^n,\tau_{j+1}^n].
\end{equation}
We extend the arcs to $[0,T]$ by constants and the integrand by zero, so
that \eqref{eq:corflow} holds on $[0,T]$. Since the arcs take values
in~$\mathcal{X}$ and $f_{\sigma_j}$ is bounded on
$\mathcal{X}\times\mathcal{M}$, the extended arcs lie within~$\delta_n$ of
uniformly bounded, uniformly Lipschitz functions. By the Arzel\`a--Ascoli
theorem and $\delta_n\to0$, along a further subsequence,
$\hat\xi^n(\cdot,j)\to\bar\xi(\cdot,j)$ uniformly on $[0,T]$ for every~$j$.
Since $f_{\sigma_j}$ is uniformly continuous on
$\mathcal{X}\times\mathcal{M}$, letting $n\to\infty$ in~\eqref{eq:corflow}
shows that $\bar\xi(\cdot,j)$ solves the flow equation of
mode~$\sigma_j$ with parameter~$\bar\mu$ on $[\bar\tau_j,\bar\tau_{j+1}]$.

The candidate~$\bar\phi$ with this jump structure, the jump
times~$\bar\tau_j$ and the arcs $\bar\xi(\cdot,j)$ on
$[\bar\tau_j,\bar\tau_{j+1}]$ therefore has $\delta_{\mathrm{flow}}=0$
for~$\bar\mu$. Its other five defect components for~$\bar\mu$ are at most
the limits of those of~$\hat\phi^n$ for~$\mu^n$, which are zero, because
the extended arcs converge uniformly and take no new values,
$\tau_j^n\to\bar\tau_j$, and $R_{\sigma,i}$, $\gamma_{\sigma,i}$ and
$\dot\gamma_{\sigma,i}$ are continuous. Hence $\delta_{\bar\mu}(\bar\phi)=0$,
and by Proposition~\ref{prop:zero}(a), $\bar\phi$ is a solution of
$\mathcal{H}_{\bar\mu}$ with initial state $(\xi_0,\sigma_0^\star)$ and at
most $J_{\max}$ jumps.

Finally, for each~$k$ and $j=j_k$, we have $t_k\in[\tau_j^n,\tau_{j+1}^n]$
for all~$n$, so $(t_k,j)\in\dom\bar\phi$ and
$\hat\xi^n(t_k,j)\to\bar\xi(t_k,j)$. Then
$h(\bar\xi(t_k,j))=y_k=h(\xi^\star(t_k,j_k^\star))$, because $h$ is
continuous, $\mathcal{L}_{\mathrm{data}}(\hat\phi^n)\to0$ and the data are
noise-free. Thus $\bar\phi$ reproduces the noise-free samples, and
Assumption~\ref{ass:ident} gives $\bar\mu=\mu^\star$.\hfill$\square$
\section{Bouncing Ball: Details and Additional Results}
\label{app:numerics}

\subsection{Settings and All Candidates of the Inverse Problem}
\label{app:ball-settings}

\begin{figure}[ht]
\centering
\includegraphics[width=0.83\textwidth]{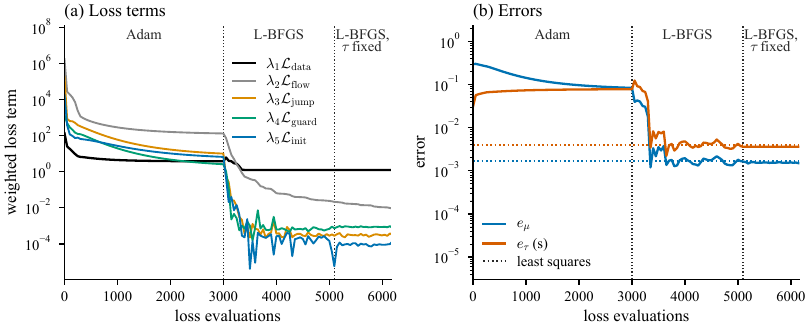}
\caption{Training of the returned candidate (inverse problem, $J=3$). (a) Weighted terms of the loss~\eqref{eq:loss}. (b) Errors of the restitution coefficient and of the impact times.}
\label{fig:history}
\end{figure}

The network weights are initialized with the Xavier method.
The two outputs of each network are scaled by $q_0=1$~m and by
$\sqrt{2gq_0}=4.43$~m/s, the speed after a fall from height~$q_0$.
Table~\ref{tab:inverse-sweep} lists all candidates of the inverse problem
for the first noise realization, and Figure~\ref{fig:history} shows the
training of the returned candidate. After the Adam stage, its errors are
still $e_\mu=0.084$ and $e_\tau=0.078$~s.

\begin{table}[ht]
\centering\small
\caption{Inverse problem for all candidates. Only $J=3$ passes the acceptance test.}
\label{tab:inverse-sweep}
\setlength{\tabcolsep}{4pt}
\resizebox{\textwidth}{!}{\input{tables/table_inverse_sweep}}
\end{table}

\subsection{Influence of the Data and of the Networks}
\label{app:ball-data}

We repeat the inverse problem with $K\in\{10,20,40,80,160\}$ samples at $\varsigma=5$~cm and with the noise levels $\varsigma\in\{0,1,2,5,10\}$~cm at $K=40$, with five realizations each (Table~\ref{tab:data}).

\begin{table}[ht]
\centering\small
\caption{Influence of the data ($K=40$, $\varsigma=5$~cm).}
\label{tab:data}
\input{tables/table_data}
\end{table}

\subsection{Transfer Learning and Parametric Surrogate}
\label{app:ball-transfer}

The base model is trained with the settings of Table~\ref{tab:settings}
on one more data set, with $\mu^\star=0.8$ and $\varsigma=1$~cm, and
passes the test with $\delta=1.8\times10^{-3}$ and $\hat\mu=0.8001$. On
the $18$ new data sets, its misfit is $3.4$ to $18$ times the noise level,
so each needs training. All $18$ trainings with transfer learning are
accepted.

Four flow networks with the inputs $(u,\mu)$ and three hidden layers of
$64$ tanh neurons, and a network with two hidden layers of $32$ neurons
for the jump times, give $35{,}820$ parameters. The jump times are
initialized from the candidate with $J=3$ trained in the forward problem
at $\mu=0.815$.

\section{Pin Extraction: Details and Additional Results}
\label{app:pin}

\subsection{Simulation and Model}
\label{app:pin-model}

\paragraph{Simulation:}
The simulation is the MuJoCo cell of \citet{tripathi2026hybrid}, with a
time step of $0.25$~ms; its screw and latch
(Figure~\ref{fig:pin-setting}(a)) play no role here. Three parts of the
simulation matter:
\begin{itemize}
\item The vertical axis of the robot is a position servo with stiffness
$10^4$~N/m. The hook therefore lags its command and springs back by about
$0.8$~mm after each slip.
\item The spring is a MuJoCo tendon with exactly the stiffness~$k$ and the
damping~$c_{\mathrm d}$ of the model.
\item The friction of the pin is a soft constraint. Its bound switches
from $\mu_s^\star N$ to $\mu_k^\star N$ when the pin moves faster than
$1$~mm/s, back when it moves slower than $0.3$~mm/s, and to zero when the
pin leaves the fit.
\end{itemize}
The sampled deflection has Gaussian noise with standard deviation
$\varsigma=25~\mu$m, which corresponds to a force of $0.05$~N. The data end
$16$~ms after the pin leaves the fit.

\paragraph{Two modeling choices:}
Two choices in \eqref{eq:pin} do not change its solutions but help
training. First, the state variable is the position~$q$, not the
deflection $y=U-q$; otherwise, every stick network would have to follow
the fast changes of $U(t)$ at the start of the pull and after each arrest.
Second, the resets at breakaways and arrests are not identities; with
identity resets, each stick network would have to end with the nonzero
velocity at which MuJoCo starts the next slip.

\subsection{Forward Problem}
\label{app:pin-forward}

\begin{figure}[t]
\centering
\begin{tikzpicture}[font=\scriptsize,
  mode/.style={draw, minimum height=5mm, inner sep=0pt, anchor=west},
  stick/.style={mode, fill=black!8, minimum width=11.5mm},
  slip/.style={mode, minimum width=4.5mm}]
  \node[stick] at (0,0)    {S};
  \node[slip]  at (1.15,0) {K};
  \node[stick] at (1.6,0)  {S};
  \node[slip]  at (2.75,0) {K};
  \node[stick] at (3.2,0)  {S};
  \node[slip]  at (4.35,0) {K};
  \node[stick] at (4.8,0)  {S};
  \node[slip]  at (5.95,0) {K};
  \node[mode, minimum width=13mm] at (6.4,0) {released};
  \foreach \x/\t in {1.15/0.5941, 2.75/0.8682, 4.35/1.1365, 5.95/1.4048}
    \node[above] at (\x,0.25) {$\t$};
  \foreach \x/\t in {1.6/0.6106, 3.2/0.8843, 4.8/1.1526, 6.4/1.4134}
    \node[below] at (\x,-0.25) {$\t$};
  \node[below] at (0,-0.25) {$0$};
  \node[below] at (7.7,-0.25) {$T$};
\end{tikzpicture}
\caption{Modes: sticks
(S), slips (K), and the released pin after the exit. Breakaway times
(in sec.) are shown above.}
\label{fig:pin-reference}
\end{figure}
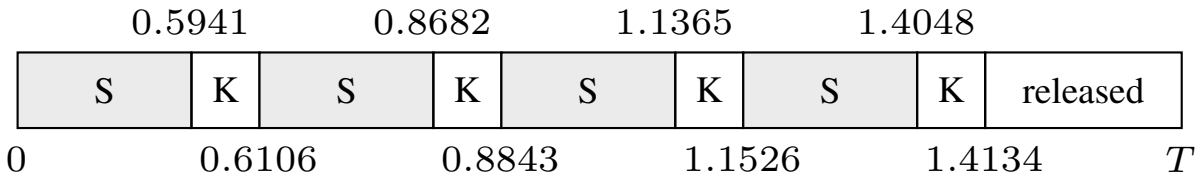

\paragraph{Results:}
The correct candidate has $e_\tau=26~\mu$s and a
defect of $2.1\times10^{-2}$. Almost all of the defect comes from the flow
residual of the last interval, where the released pin oscillates. The last
stage of Table~\ref{tab:pin-settings}, on all networks with the jump times
fixed, lowers the defect to $3.1\times10^{-3}$. For a wrong jump
structure, the marching reproduces the reference as long as the two
structures agree, so the defect comes from the last intervals. For
example, the candidate $\mathsf{SKSKSKSKS}$ has the first seven jump times
of the reference.

\paragraph{Variants that fail:}
Training all networks together from equally spaced jump times, with the
schedule of Table~\ref{tab:pin-settings}, fails: the correct jump
structure ends with a defect of $1.2$ and $e_\tau=0.49$~s. Training the
jump times in the last stage as well gives a defect of
$4.8\times10^{-3}$, below the tolerance, but wrong jump times and states:
$e_\tau=7.5$~ms, $e_y=14\%$, and $e_v=111\%$. The stuck pin creeps
slightly, and the breakaways shift. A slow creep has a small flow
residual, so the loss barely changes in this direction.

\subsection{Inverse Problem}
\label{app:pin-inverse}

\paragraph{Unit of time:}
Each candidate is trained with the stages of
Table~\ref{tab:pin-settings}. The flow residual in the loss is
proportional to the unit of time, so this unit sets the weight of the flow
term relative to the data term. The choice matters because a slip changes
the velocity of the pin by $0.5$~m/s within $17$~ms, whereas a stick lasts
up to $0.6$~s.

\paragraph{Results:}
After $12{,}000$ iterations of the last stage, the defects of the five
correct candidates, one per noise realization, are $6.3\times10^{-3}$ to
$8.4\times10^{-3}$. With only $6000$ iterations, the correct candidate of
the second noise realization is not yet accepted. All defects are given
with the time in units of $0.1$~s; of the defect terms, only $\delta_D$
depends on this unit, and it is zero for the five returned candidates.

The defects stay close to the tolerance because MuJoCo differs from the
model. In MuJoCo, the stuck pin creeps by $82~\mu$m in total over the four
sticks, which is $4.2\times10^{-3}$ in units of $L_{\mathrm{fit}}$,
whereas in the model the lift is constant during a stick. A candidate that
follows this creep therefore has
$\delta_{\mathrm{flow}}\ge4.2\times10^{-3}$.
Table~\ref{tab:pin-candidates} lists the candidates of the first noise
realization.

\begin{table}[ht]
\centering\small
\caption{Pin extraction for all jump structures.}
\label{tab:pin-candidates}
\setlength{\tabcolsep}{4pt}
\input{tables/table_pin_candidates}
\end{table}

\subsection{Parametric Surrogate}
\label{app:pin-surrogate}

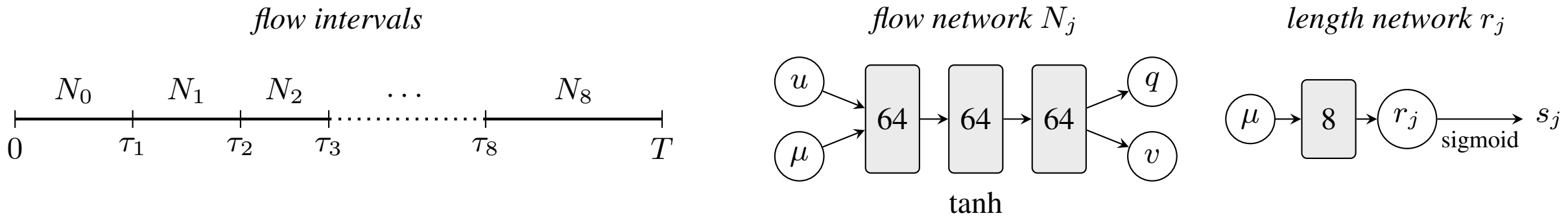
\begin{figure*}[t]
\centering
\begin{tikzpicture}[
  font=\footnotesize, >=stealth,
  io/.style={circle, draw, minimum size=5mm, inner sep=0pt},
  layer/.style={draw, rounded corners=1.5pt, fill=black!8,
    minimum width=5.5mm, minimum height=11mm, inner sep=0pt},
  title/.style={font=\footnotesize\itshape},
]
\node[title] at (3.3,1.0) {flow intervals};
\draw[thick] (0,0) -- (3.2,0);
\draw[thick, dotted] (3.2,0) -- (4.8,0);
\draw[thick] (4.8,0) -- (6.6,0);
\foreach \x/\lab in {0/0, 1.2/\tau_1, 2.3/\tau_2, 3.2/\tau_3, 4.8/\tau_8, 6.6/T}
  {\draw (\x,-0.09) -- (\x,0.09); \node[below] at (\x,-0.07) {$\lab$};}
\foreach \x/\lab in {0.6/N_0, 1.75/N_1, 2.75/N_2, 5.7/N_8}
  \node[above] at (\x,0.04) {$\lab$};
\node[above] at (4.0,0.04) {$\cdots$};
\begin{scope}[xshift=8.0cm]
  \node[title] at (1.8,1.0) {flow network $N_j$};
  \node[io] (u)  at (0, 0.38) {$u$};
  \node[io] (m1) at (0,-0.38) {$\mu$};
  \node[layer] (h1) at (0.95,0) {64};
  \node[layer] (h2) at (1.8,0)  {64};
  \node[layer] (h3) at (2.65,0) {64};
  \node[io] (q)  at (3.6, 0.38) {$q$};
  \node[io] (v)  at (3.6,-0.38) {$v$};
  \draw[->] (u) -- (h1); \draw[->] (m1) -- (h1);
  \draw[->] (h1) -- (h2); \draw[->] (h2) -- (h3);
  \draw[->] (h3) -- (q); \draw[->] (h3) -- (v);
  \node at (1.8,-0.85) {tanh};
\end{scope}
\begin{scope}[xshift=12.6cm]
  \node[title] at (1.5,1.0) {length network $r_j$};
  \node[io] (m2) at (0,0) {$\mu$};
  \node[layer, minimum height=8mm] (g) at (0.8,0) {8};
  \node[io, minimum size=6mm] (r) at (1.6,0) {$r_j$};
  \node (s) at (3.05,0) {$s_j$};
  \draw[->] (m2) -- (g); \draw[->] (g) -- (r);
  \draw[->] (r) -- node[below, font=\scriptsize] {sigmoid} (s);
\end{scope}
\end{tikzpicture}
\caption{Architecture of the parametric surrogate. Left: each flow
interval has its own flow network~$N_j$, and the jump times $\tau_j$
depend on~$\mu$. Right: a flow network~$N_j$ and a length
network~$r_j$. Interval~$j$ takes the fraction
$s_j=\operatorname{sigmoid}(r_j(\mu))$ of the time remaining
after~$\tau_j$.}
\label{fig:surrogate}
\end{figure*}

\paragraph{Architecture:}
The surrogate has one network $N_j$ per flow interval, $j=0,\dots,8$
(Figure~\ref{fig:surrogate}). Each $N_j$ maps $(u,\mu)$ to $(q,v)$ through
three hidden layers of $64$ tanh neurons. The jump times are also learned
as functions of~$\mu$: interval~$j$ takes the fraction
$\operatorname{sigmoid}(r_j(\mu))$ of the time that is left, where $r_j$ is
a small network with one hidden layer of $8$ neurons. That is, with
$\tau_0=0$,
\[
\tau_{j+1}=\tau_j+\operatorname{sigmoid}\big(r_j(\mu)\big)\,(T-\tau_j),
\qquad j=0,\dots,7,
\]
and the last interval ends at~$T$. Since $\tau_{j+1}$ depends only on
$r_0,\dots,r_j$, the networks is trained one interval at a time.

\paragraph{Training:}
The loss is
averaged over $11$ equally spaced values of $\mu$ in $[0.295,0.305]$, with
at most $3000$ L-BFGS iterations per step.
All networks are trained
together for $10{,}000$ L-BFGS iterations on $21$ equally spaced values of
$\mu$ in the same range, with the jump times fixed.

\paragraph{Results:}
The test set $\mathcal{M}'$ has $57$ values of $\mu$, spaced $0.00025$
apart, which is half the spacing of the final training values. At
$\mu=0.295$, $0.300$, and $0.305$, the jump-time errors are $0.23$,
$0.016$, and $0.13$~ms. The largest defect on $\mathcal{M}'$ is
$9.3\times10^{-3}$.

%% file: tables/table_inverse_sweep.tex
\begin{tabular}{rccccccccccc}
\toprule
$J$ & loss & misfit (cm) & $\delta_{\mathrm{init}}$ & $\delta_{\mathrm{flow}}$ & $\delta_{\mathrm{jump}}$ & $\delta_{\mathrm{guard}}$ & $\delta_C$ & $\delta_D$ & $\delta$ & $\hat\mu$ & accepted \\
\midrule
0 & $2.68{\times}10^{4}$ & $748$ & $0.41$ & $0.94$ & -- & -- & $16$ & -- & $16$ & $0.5000$ & no \\
1 & $830$ & $125$ & $8.9{\times}10^{-2}$ & $0.14$ & $2.9{\times}10^{-2}$ & $7.3{\times}10^{-2}$ & $3.7$ & $0$ & $3.7$ & $1.0000$ & no \\
2 & $14.5$ & $19.0$ & $3.2{\times}10^{-4}$ & $2.7{\times}10^{-3}$ & $4.1{\times}10^{-4}$ & $8.9{\times}10^{-4}$ & $0.32$ & $0$ & $0.32$ & $0.8674$ & no \\
3 & $1.26$ & $5.60$ & $1.1{\times}10^{-4}$ & $1.4{\times}10^{-3}$ & $1.6{\times}10^{-4}$ & $2.7{\times}10^{-4}$ & $0$ & $0$ & $1.4{\times}10^{-3}$ & $0.8015$ & yes \\
4 & $7.25$ & $13.2$ & $5.7{\times}10^{-4}$ & $8.3{\times}10^{-3}$ & $6.3{\times}10^{-4}$ & $1.2{\times}10^{-3}$ & $4.7{\times}10^{-4}$ & $0$ & $8.3{\times}10^{-3}$ & $0.7352$ & no \\
5 & $14.1$ & $18.5$ & $1.2{\times}10^{-3}$ & $6.8{\times}10^{-3}$ & $2.4{\times}10^{-3}$ & $2.4{\times}10^{-3}$ & $2.1{\times}10^{-3}$ & $0$ & $6.8{\times}10^{-3}$ & $0.6805$ & no \\
6 & $18.1$ & $21.0$ & $4.3{\times}10^{-4}$ & $7.8{\times}10^{-3}$ & $1.9{\times}10^{-3}$ & $2.0{\times}10^{-3}$ & $1.7{\times}10^{-3}$ & $0$ & $7.8{\times}10^{-3}$ & $0.6521$ & no \\
\bottomrule
\end{tabular}

%% file: tables/table_data.tex
\begin{tabular}{rr c cc c cc}
\toprule
$K$ & $\varsigma$ [cm] & correct $J$ & \multicolumn{2}{c}{$e_\mu$} & $e_\mu$, least squares & $e_\tau$ [s] & $e_\xi$ \\
\cmidrule(lr){4-5}
 & & & median & max & median & median & median \\
\midrule
10 & 5 & 4/5 & $2.8\times 10^{-3}$ & $2.0\times 10^{-2}$ & $2.3\times 10^{-3}$ & $6.1\times 10^{-3}$ & $8.6\times 10^{-2}$ \\
20 & 5 & 5/5 & $1.9\times 10^{-3}$ & $8.5\times 10^{-3}$ & $5.1\times 10^{-3}$ & $4.4\times 10^{-3}$ & $6.2\times 10^{-2}$ \\
40 & 5 & 5/5 & $1.5\times 10^{-3}$ & $4.4\times 10^{-3}$ & $1.7\times 10^{-3}$ & $3.6\times 10^{-3}$ & $4.9\times 10^{-2}$ \\
80 & 5 & 5/5 & $2.2\times 10^{-3}$ & $4.6\times 10^{-3}$ & $2.2\times 10^{-3}$ & $5.3\times 10^{-3}$ & $7.2\times 10^{-2}$ \\
160 & 5 & 5/5 & $1.2\times 10^{-3}$ & $4.1\times 10^{-3}$ & $1.4\times 10^{-3}$ & $3.1\times 10^{-3}$ & $4.2\times 10^{-2}$ \\
\midrule
40 & 0 & 5/5 & $1.5\times 10^{-5}$ & $1.8\times 10^{-5}$ & $<10^{-10}$ & $8.7\times 10^{-6}$ & $1.7\times 10^{-4}$ \\
40 & 1 & 5/5 & $4.3\times 10^{-4}$ & $6.9\times 10^{-4}$ & $3.6\times 10^{-4}$ & $7.7\times 10^{-4}$ & $1.1\times 10^{-2}$ \\
40 & 2 & 5/5 & $6.3\times 10^{-4}$ & $1.7\times 10^{-3}$ & $7.1\times 10^{-4}$ & $1.6\times 10^{-3}$ & $2.2\times 10^{-2}$ \\
40 & 5 & 5/5 & $1.5\times 10^{-3}$ & $4.4\times 10^{-3}$ & $1.7\times 10^{-3}$ & $3.6\times 10^{-3}$ & $4.9\times 10^{-2}$ \\
40 & 10 & 5/5 & $2.4\times 10^{-3}$ & $8.0\times 10^{-3}$ & $3.2\times 10^{-3}$ & $5.6\times 10^{-3}$ & $7.7\times 10^{-2}$ \\
\bottomrule
\end{tabular}

%% file: tables/table_pin_candidates.tex
\begin{tabular}{@{}clccccccc@{}}
\toprule
$J$ & modes & $\delta$ & $\delta_C$ & $\delta_D$ & misfit ($\mu$m) & $\hat\mu_s$ & $\hat\mu_k$ & accepted \\
\midrule
0 & $\mathsf{S}$ & $1.94$ & $0$ & -- & $588.3$ & $0.5000$ & $0.3500$ & no \\
1 & $\mathsf{SK}$ & $1.17$ & $0.56$ & $0$ & $178.3$ & $0.4204$ & $0.1000$ & no \\
2 & $\mathsf{SKS}$ & $3.33$ & $7.4\times10^{-3}$ & $0$ & $940.0$ & $0.4052$ & $0.3435$ & no \\
2 & $\mathsf{SKR}$ & $3.32$ & $2.1\times10^{-2}$ & $0$ & $748.8$ & $0.4470$ & $0.3362$ & no \\
3 & $\mathsf{SKSK}$ & $2.55$ & $0.24$ & $0$ & $944.1$ & $0.5041$ & $0.3233$ & no \\
4 & $\mathsf{SKSKS}$ & $1.11$ & $4.6\times10^{-2}$ & $0$ & $837.5$ & $0.4441$ & $0.3207$ & no \\
4 & $\mathsf{SKSKR}$ & $1.12$ & $3.0\times10^{-2}$ & $0.20$ & $733.0$ & $0.4432$ & $0.3353$ & no \\
5 & $\mathsf{SKSKSK}$ & $1.00$ & $0.25$ & $0$ & $854.0$ & $0.4724$ & $0.3105$ & no \\
6 & $\mathsf{SKSKSKS}$ & $1.85$ & $5.7\times10^{-2}$ & $0.57$ & $736.7$ & $0.3583$ & $0.3223$ & no \\
6 & $\mathsf{SKSKSKR}$ & $1.64$ & $2.3\times10^{-2}$ & $0$ & $600.8$ & $0.4173$ & $0.3503$ & no \\
7 & $\mathsf{SKSKSKSK}$ & $1.01$ & $0.35$ & $0$ & $510.4$ & $0.4310$ & $0.2430$ & no \\
8 & $\mathsf{SKSKSKSKS}$ & $0.50$ & $0.30$ & $0$ & $425.6$ & $0.4477$ & $0.2629$ & no \\
8 & $\mathsf{SKSKSKSKR}$ & $7.2\times10^{-3}$ & $2.7\times10^{-4}$ & $0$ & $24.7$ & $0.4514$ & $0.3000$ & yes \\
9 & $\mathsf{SKSKSKSKSK}$ & $1.84$ & $0.33$ & $0.16$ & $702.9$ & $0.3542$ & $0.3704$ & no \\
\bottomrule
\end{tabular}